\documentclass[letterpaper, 10 pt, conference]{ieeeconf}

\IEEEoverridecommandlockouts                              
\usepackage{graphics}
\usepackage{epsfig}
\usepackage{times}
\usepackage{amsmath, amssymb, mathtools, bm}
\usepackage{cite}
\usepackage{hyperref}
\usepackage{booktabs}
\usepackage{algorithm}
\usepackage{algpseudocode}

\usepackage[capitalise]{cleveref}

\newcommand{\F}{\mathrm{F}}
\newcommand{\R}{\mathbb{R}}
\newcommand{\I}{\mathrm{I}}
\newcommand{\K}{\mathbb{K}}
\newcommand{\Z}{\mathcal{Z}}
\newcommand{\normF}[1]{\left\| #1 \right\|_{\F}}
\newcommand{\norm}[2]{\left\| #2 \right\|_{#1}}
\newcommand{\normtwo}[1]{\left\| #1 \right\|_{2}}

\newcommand{\E}[1]{\mathbb{E}\left[ #1 \right]}
\newcommand{\cov}[1]{\text{Cov}\left[ #1 \right]}
\newcommand{\Prob}[1]{\Pr\left( #1 \right)}
\newcommand{\normal}[2]{\mathcal{N}\left( #1 ,\, #2 \right)}
\newcommand{\kron}{\otimes}

\newtheorem{theorem}{Theorem}
\newtheorem{corollary}{Corollary}
\newtheorem{assumption}{Assumption}
\crefname{assumption}{Assumption}{Assumptions}
\Crefname{assumption}{Assumption}{Assumptions}

\newtheorem{lemma}{Lemma}
\newtheorem{proposition}{Proposition}
\newtheorem{remark}{Remark}

\def\BibTeX{{\rm B\kern-.05em{\sc i\kern-.025em b}\kern-.08em
    T\kern-.1667em\lower.7ex\hbox{E}\kern-.125emX}}
\begin{document}

\title{Stochastic Model Predictive Control with Bilinear Gaussian Process-Koopman Models}

\author{Abhigyan Majumdar$^{1}$, Navid Mojahed$^{1}$ and Shima Nazari$^{1}$
    \thanks{*This work was not supported by any organization}
    \thanks{$^{1}$The authors are with the Department of Mechanical and Aerospace Engineering, University of California Davis, Davis, CA 95616, USA
            {\tt\small abmajumdar@ucdavis.edu, snazari@ucdavis.edu}}
}

\maketitle

\begin{abstract}
    Gaussian Process (GP) models provide principled uncertainty quantification for learning-based control, but multi-step prediction is computationally expensive and generally results in non-Gaussian distributions. GP-Koopman models avoid this by placing GPs on the Koopman observables, so that the lifted distributions evolve linearly with exact Gaussian recursions. In this work, we extend GP-Koopman models to bilinear realizations of control-affine systems, characterize when they yield exact Gaussian propagation, and learn them from data by extending inverted GP optimization. Using a linearized surrogate, we formulate a GP-Koopman stochastic model predictive control (GPK-SMPC) problem whose chance constraints reduce to analytical tightenings, resulting in a convex problem. We establish recursive feasibility of the problem under exact state feedback, bounded prediction errors and a common contractive feedback gain, and validate the same on a scalar bistable system and the controlled predator-prey dynamics. In the case of a differential drive robot, where the learnt model does not meet the conditions for recursive feasibility, we show via Monte-Carlo simulation, that GPK-SMPC results in uncertainty-aware safe trajectories without the need for heuristic safety margins even in the presence of non-Gaussian measurement noise.
\end{abstract}


\section{INTRODUCTION}
Safe navigation in dynamic environments requires real-time control of nonlinear robotic systems in the presence of model uncertainty, imperfect state measurements and obstacle avoidance constraints \cite{mohanan2018SurveyRoboticMotion}. Model predictive control (MPC) provides a natural framework for incorporating such constraints into planning and control. However, the computational burden of nonlinear MPC (NMPC) can limit its application to real-time robot motion control \cite{mayne2000constrained,worthmann2016ModelPredictiveControl}.

The Koopman operator provides an alternative by representing nonlinear dynamics through the linear evolution of observable functions in an infinite-dimensional Hilbert space \cite{koopman1931HamiltonianSystemsTransformation,brunton2022ModernKoopmanTheory}. In practice, extended dynamic mode decomposition (eDMD) and related methods estimate an finite-dimensional approximation to the Koopman operator from system trajectories \cite{williams2015DataDrivenApproximation, korda2018ConvergenceExtendedDynamic}. While the linear structure enables computationally simple convex linear MPC (LMPC), linear Koopman models can lack sufficient prective accuracy across operating regions \cite{bruder2021advantages, goswami2022BilinearizationReachabilityOptimal}. Bilinear Koopman models have been proposed to improve predictive accuracy, while corresponding linearized surrogates have been shown to achieve competitive performance while yielding a convex quadratic program (QP) \cite{abtahi2026efficient}.

Since fintie-dimensional Koopman realizations are inherently approximate, corresponding MPC schemes must account for model mismatch via heuristic safety margins \cite{abtahi2026efficient}, or structured approaches like control barrier functions \cite{drgona2026cbfKMPC} which requires defining and verifying a suitable barrier function \cite{mesbah2016stochastic, zhu2019ChanceConstrainedCollision}. Stochastic MPC (SMPC) instead uses chance constraints to balance performance against an allowable probability of constraint violation \cite{mesbah2016stochastic}. In Koopman-based SMPC, model mismatch has been represented as an additive disturbance \cite{kim2025KSMPCKoopmanOperatorBased, liu2026koopman} or quantified through a polynomial chaos expansion of the Koopman operator \cite{tan2026koopman}.

An alternative approach is to learn a model that quantifies its own uncertainty. In this regard, Gaussian Process Regression (GPR) \cite{rasmussen2006GaussianProcessesMachine} offers principled model uncertainty quantification and has been integrated into learning-based MPC \cite{hewing2020LearningBasedModel, scampicchio2025GaussianProcessesDynamics}, where they learn the full dynamics \cite{kamthe2018data} or the residual of a nominal model \cite{hewing2020CautiousModelPredictive}.
Recursive multi-step prediction with GP dynamics generally yields non-Gaussian distributions \cite{hewing2020CautiousModelPredictive, scampicchio2025GaussianProcessesDynamics} and this has been addressed in different ways in GP-based SMPC algorithms, like moment matching \cite{kamthe2018data}, Taylor linearization of the predictive mean and variance \cite{hewing2020CautiousModelPredictive}, or Monte Carlo sampling \cite{bradford2020StochasticDataDriven} to name a few.

Notably, GP-Koopman models avoid this altogether by placing the GP on the Koopman observables, or lifting functions, rather than directly on the dynamics \cite{lian2020gaussian, loya2023KoopmanOperatorBased, majumdar2026inverted} (see also \cite{lian2019LearningFeatureMaps,bevanda2025KoopmanEquivariantGaussianProcesses}).
The resulting Gaussian uncertainty in the lifted state can be propagated analytically through linear dynamics, retainaing the computational simplicity lost in GP-based SMPC approaches.

In our prior work \cite{majumdar2026inverted}, we introduced inverted GP optimization for Koopman operator learning (iGPK) for autonomous systems. We treated the unknown lifted targets of the GP observables as learnable virtual targets and substituted used variable projection to obtain a simplified optimization problem. This allowed the observables and the operator to be learned jointly without a separate subspace identification stage. Here, we extend iGPK to control-affine systems and use the propagated Gaussian distribution to tighten chance constraints. This requires tractable uncertainty propagation for a bilinear realization and a way to preserve feasibility as the prediction model changes. Our primary contributions are
\begin{enumerate}
    \item We extend GP-Koopman models to bilinear realizations of control-affine systems and characterize the conditions for exact realization. We derive exact Gaussian prediction recursions for deterministic input sequences and extend iGPK to jointly learn the virtual targets and kernel hyperparameters from trajectory data.
    \item We develop a linearized bilinear GP-Koopman surrogate that enables analytical propagation of predictive uncertainty under affine lifted-state feedback. The resulting state and input chance constraints admit analytical deterministic tightenings, yielding a convex quadratically constrained quadratic program (QCQP) that can be solved as a second-order cone program.
    \item We establish sufficient conditions for recursive feasibility of the tightened GPK-SMPC problem under successive model updates and covariance resets. Using a common stabilizing feedback gain, we derive constraint tightenings, a robustly invariant terminal set and an explicit condition on the admissible prediction horizon.
\end{enumerate}
Further, we evaluate the proposed framework on a scalar bistable system, a controlled predator-prey system and a differential-drive robot. Even in the presence of non-Gaussian measurement noise, the proposed controller achieves computationally efficient, collision-free navigation without additional heuristic safety margins.

\section{PRELIMINARIES}
\label{sec: prelim}
\subsection{The Koopman Operator}
This section provides a short introduction to the Koopman operator, focusing on discrete-time dynamical systems. More detailed treatments are available in the literature \cite{mezic2005SpectralPropertiesDynamical, brunton2022ModernKoopmanTheory}.

Consider a discrete-time nonlinear autonomous dynamical system, $x_{k+1} = f\left(x_k\right)$, such that, $x_k\in\mathbb{X}\subset\mathbb{R}^{n_x}$, and $f:\mathbb{X}\to\mathbb{X}$. Let $\mathcal F$ be an infinite-dimensional space of scalar observables $\phi:\mathbb X\to\R$ that is closed under composition with $f$. The Koopman operator $\mathcal K:\mathcal F\to\mathcal F$ \cite{koopman1931HamiltonianSystemsTransformation} is the linear map defined by
\begin{equation}
    \label{KObasic}
    (\mathcal K\phi)(x_k)=(\phi\circ f)(x_k)=\phi(x_{k+1}),\quad \phi\in\mathcal F.
\end{equation}
For computation, we choose a finite dictionary $\Phi=[\phi_1,\ldots,\phi_{n_z}]^\top$ and seek a matrix $\K$ such that $\Phi(f(x))\approx\K\Phi(x)$. Applying $\Phi$ columnwise to snapshot data, eDMD \cite{williams2015DataDrivenApproximation} estimates $\K_{\mathrm{eDMD}}\in\R^{n_z\times n_z}$ and the reconstruction matrix $C_{\mathrm{eDMD}}\in\R^{n_x\times n_z}$ by least squares error minimization
\begin{equation}
    \label{eq: eDMD sol}
    \mathbb{K}_{\text{eDMD}} = \Phi(X^+)\Phi(X)^\dagger,\quad C_{\text{eDMD}} = X\Phi(X)^\dagger
\end{equation}
where $(\cdot)^\dagger$ denotes the Moore--Penrose pseudoinverse. For $n_T$ trajectories of $N$ transitions each, $X=[X^{(1)},\ldots,X^{(n_T)}]$ with $X^{(j)}=[x_0^{(j)},\ldots,x_{N-1}^{(j)}]$. The corresponding columns of $X^+$ are $x_{k+1}^{(j)}$ for $k=0,\ldots,N-1$, so $X,X^+\in\R^{n_x\times Nn_T}$. For systems with control inputs, linear \cite{williams2015DataDrivenApproximation} and bilinear \cite{bruder2021advantages} lifted realizations can be identified analogously. We adopt the latter in \cref{sec: bl-gpk}.

\subsection{GP-Koopman Models}
GPs provide a Bayesian approach to learning input-output mappings from data with principled uncertainty quantification. GPs define a distribution over functions such that function values at any finite set of inputs are jointly Gaussian \cite{rasmussen2006GaussianProcessesMachine}. GP-Koopman models \cite{lian2020gaussian} model each observable $\phi_i$ as a Gaussian Process Observable (GPO)
\begin{equation}
    \label{eq: def GPO}
    \phi_i \sim \mathcal{GP}\left(0,k^i(x,x')\right),\quad
    \phi_i(x) \sim \mathcal{N}\left(\mu_i(x), v_i(x)\right)
\end{equation}
where $k^i$ is a positive semi-definite kernel, e.g., the squared exponential kernel $k(x,x') = \sigma_f^2 \exp\left(-\normtwo{x-x'}^2/2l^2\right)$, and $\mu_i(x)$ and $v_i(x)$ are the posterior mean and variance, conditioned on training data $\mathcal{D}_i$ and the hyperparameter vector $\theta_i$. As in prior GP-Koopman models \cite{lian2020gaussian, loya2023KoopmanOperatorBased, majumdar2026inverted}, we use an independent GPO for each lifted dimension, so that cross-covariance between lifted states only arises through linear propagation, which keeps the formulation simple and computationally fast.

The GPOs are trained on $\mathcal{D}_i=(X_0,Z_{0,\,i})$, where $X_0=[x_0^{(1)},\,\dots,\,x_0^{(n_T)}]$ collects the initial conditions of the training trajectories (or, more generally, any common set of $p$ centers in $\mathbb{X}$), and $Z_{0,\,i}$ are the corresponding targets in the $i$-th lifted dimension. The posterior mean and covariance for zero prior mean are
\begin{subequations}
    \begin{align}
        \label{eq: gp posterior mean}
        \mu_i(x) & = Z_{0,\,i}^\top\left[k^i(X_0,X_0) + \sigma_i^2 \I\right]^{-1} k^i(X_0,x), \\
        \label{eq: gp posterior covariance}
        \begin{split}
            v_i(x,x') & = k^i(x, x')                                                                \\
                      & \ \ - k^i(x,X_0)\left[k^i(X_0,X_0) + \sigma_i^2 \I\right]^{-1}k^i(X_0, x'),
        \end{split}
    \end{align}
\end{subequations}
with $v_i(x)=v_i(x,x)$, $\sigma_i$ is the noise hyperparameter, included in $\theta_i$. The lifted mean, $\mu_k=[\mu_1(x_k),\,\dots,\,\mu_{n_z}(x_k)]^\top$, and covariance, $\mathcal{V}_k=\text{diag}(v_1(x_k),\dots, v_{n_z}(x_k))$, are propagated by the finite-dimensional Koopman matrix, $\K\in\R^{n_z\times n_z}$, and projected to the physical space by $C\in\R^{n_x\times n_z}$
\begin{equation}
    \label{def vz prop}
    \begin{split}
        \mu_{k+1} & = \mathbb{K} \mu_k,\quad \mathcal{V}_{k+1} = \mathbb{K} \mathcal{V}_k \mathbb{K}^\top, \\
        \hat{x}_k & = C \mu_k,\quad\ \ \hat{V}_k = C \mathcal{V}_k C^\top
    \end{split}
\end{equation}
Compactly, the stacked GPOs form a vector-valued GP posterior, $\Phi\sim\mathcal{GP}(m,\,K)$, with $m(x)=[\mu_1(x),\,\dots,\,\mu_{n_z}(x)]^\top$ and $K(x,x')=\text{diag}\left(v_1(x,x'),\,\dots,\,v_{n_z}(x,x')\right)$, so that $z_0=\Phi(x_0)\sim\normal{m(x_0)}{K(x_0,x_0)}$. This notation, with $\mu_k$ and $V_k$ denoting the lifted mean and covariance at time-step $k$, is used in the rest of the paper.

\subsubsection*{iGPK Model Identification}
Learning a GP-Koopman model is posed as \cite{lian2019LearningFeatureMaps, lian2020gaussian, loya2023KoopmanOperatorBased}
\begin{equation}
    \label{eq: cost lian2019}
    \min_{\mathbb{K},\ C,\ \Phi} \normF{\Phi(X^+) - \mathbb{K}\Phi(X)}^2 + \normF{X - C\Phi(X)}^2
\end{equation}
which earlier works solve in two decoupled stages, subspace identification followed by GPR, leaving operator learning uninformed by the GPOs, sensitive to measurement noise and generally produce suboptimal representations \cite{majumdar2026inverted}. Instead, the iGPK method \cite{majumdar2026inverted} substitutes the least-squares solutions, Eq.~\eqref{eq: eDMD sol}, for $\mathbb{K}$ and $C$ \cite{golub2003separable, barligea2023generalized}, giving the reduced problem
\begin{equation}
    \label{eq: igpk reduced cost}
    \begin{split}
        \min_{\Phi}\; & \normF{\Phi(X^+) - \mathbb{K}^*(\Phi)\,\Phi(X)}^2 \\
                      & + \normF{X - C^*(\Phi)\,\Phi(X)}^2
    \end{split}
\end{equation}
with $\mathbb{K}^*(\Phi)=\Phi(X^+)\Phi(X)^\dagger$ and $C^*(\Phi)=X\Phi(X)^\dagger$. Since the lifted targets are unavailable, iGPK treats them as learnable \emph{virtual targets}, $Z=[Z_{0,1},\,\dots,\,Z_{0,n_z}]^\top$, which shape $\Phi$ through Eq.~\eqref{eq: gp posterior mean} and are optimized by gradient descent on Eq.~\eqref{eq: igpk reduced cost}, while the kernel hyperparameters $\Theta=\{\theta_i\}_{i=1}^{n_z}$ are optimized by maximizing the marginal likelihood of the optimal virtual targets. This framework allows joint learning of the Koopman matrices and GPOs and was it was shown in our prior work that it produces GP-Koopman models with improved accuracy and noise robustness. In this work, we extend this approach to bilinear GP-Koopman models in \cref{sec: bl-gpk}. Further details on iGPK can be found in Majumdar et al.~\cite{majumdar2026inverted}.

\section{Bilinear GP-Koopman Model}
\label{sec: bl-gpk}
Existing literature \cite{lian2019LearningFeatureMaps, lian2020gaussian,loya2023KoopmanOperatorBased} shows usage of GPK models for optimal control of nonlinear systems like the Duffing Oscillator or DC motor. Bruder et al.~\cite{bruder2021advantages} showed that a control-affine system may admit a bilinear Koopman realization even when a linear realization does not exist. For the discretely sampled flow of a control-affine nonlinear dynamical system defined as
\begin{equation}
    \label{eq: nonlin sys}
    x_{k+1} = f_d(x_k, u_k),
\end{equation}
we define a bilinear GP-Koopman (BL-GPK) model using a GP lift $\Phi:\mathbb X\to\R^{n_z}$. Given the measured initial state $x_0\in\mathbb X\subseteq\R^{n_x}$, the model is
\begin{subequations}
    \label{eq: bl-gpk model}
    \begin{align}
        z_0         & = \Phi(x_0) \sim \normal{\mu_0}{V_0},                     \\
        \begin{split}
            z_{k+1} & = A z_{k} + B u_{k} + F \left(u_{k} \otimes z_{k}\right),
        \end{split} \\
        \hat{y}_{k} & = C_y z_k, \quad \hat{x}_{k} = C_x z_k,
    \end{align}
\end{subequations}
$F = \left[ F_1,\ \dots,\ F_{n_u} \right]$ is the larger concatenated matrix for efficient representation using the Kronecker product ($\otimes$) \cite{van2000ubiquitous}. Further, we define $\mathcal A(u):=A+\sum_{j=1}^{n_u}[u]_jF_j$, so that $Az+Bu+F(u\otimes z)=\mathcal A(u)z+Bu$.

For $\Phi\sim\mathcal{GP}(m,K)$, the mean $m:\mathbb X\to\R^{n_z}$ and the matrix-valued covariance $K(x,x')=\cov{\Phi(x),\Phi(x')}\in\R^{n_z\times n_z}$ give $\mu_0=m(x_0)$ and $V_0=K(x_0,x_0)$ in \cref{eq: bl-gpk model}. We first characterize when the GP lift follows the bilinear dynamics exactly. We then derive the distribution of the lifted trajectory for deterministic inputs.

\begin{lemma}[Bilinear GPK Realization]
    \label{lem:gp-bilinear}
    For the BL-GPK model in \cref{eq: bl-gpk model}, with fixed system matrices, the GP observables realize the bilinear dynamics of the sampled system
    \begin{equation}
        \label{eq: gp-realization}
        \begin{split}
             & \Phi(f_d(x,u)) = \mathcal A(u) \Phi(x) + B u \quad \text{a.s.},                    \\
             & \ \forall x\in \mathbb{X}, u\in \mathbb{U},\ \text{s.t.}\ f_d(x,u) \in \mathbb{X},
        \end{split}
    \end{equation}
    if and only if, for all $x,\,x' \in \mathbb{X}$, $u\in\mathbb{U}$, and $f_d(x,u)\in\mathbb{X}$,
    \begin{subequations}\label{eq: gp-conditions}
        \begin{align}
            m\big(f_d(x,u)\big)    & = \mathcal A(u)\,m(x)+Bu, \label{eq: gp-cond-mean}   \\
            K\big(f_d(x,u),x'\big) & = \mathcal A(u)\,K(x,x'). \label{eq: gp-cond-kernel}
        \end{align}
    \end{subequations}
\end{lemma}

\begin{proof}
    Let $\tilde\Phi:=\Phi-m$ and $e:=\Phi(f_d(x,u))-\mathcal A(u)\Phi(x)-Bu$. Since $\Phi$ is a GP, $\Phi(f_d(x,u))$ and $\Phi(x)$ are jointly Gaussian. Their affine image $e$ is therefore Gaussian.

    \emph{Necessity.}
    If $e=0$ a.s., then taking expectations gives~\cref{eq: gp-cond-mean},
    and hence $\tilde\Phi(f_d(x,u))=\mathcal A(u)\tilde\Phi(x)$ a.s. Multiplying on the right by $\tilde\Phi(x')^\top$ and taking expectations gives
    \begin{equation*}
        K(f_d(x,u),x')=\mathcal A(u)K(x,x'),
    \end{equation*}
    which is \cref{eq: gp-cond-kernel}.

    \emph{Sufficiency.}
    By~\cref{eq: gp-cond-mean}, $\mathbb E[e]=0$. Write $x^+:=f_d(x,u)$
    and $\mathcal A:=\mathcal A(u)$. Applying~\cref{eq: gp-cond-kernel} with $x'=x^+$ and $x'=x$, together with the symmetry $K(x',x)=K(x,x')^\top$, gives $K(x^+,x^+)=\mathcal AK(x,x^+)$, $K(x^+,x)=\mathcal AK(x,x)$ and $K(x,x^+)=K(x,x)\mathcal A^\top$. In particular, $K(x^+,x^+)=\mathcal A K(x,x^+)=\mathcal A K(x,x)\mathcal A^\top$. Each term in the covariance below is therefore $\mathcal A K(x,x)\mathcal A^\top$ up to its sign, so the terms in
    \begin{equation*}
        \begin{split}
            \cov{e} & = K(x^+,x^+)-K(x^+,x)\mathcal A^\top -\mathcal AK(x,x^+) \\
                    & \quad + \mathcal AK(x,x)\mathcal A^\top
        \end{split}
    \end{equation*}
    cancel in pairs, and so $e=0$ a.s., establishing \cref{eq: gp-realization}.

    \emph{Consistency.}
    Since $x_0$ is measured and $\{u_k\}$ is deterministic, the trajectory
    $x_k$ is deterministic, and $\Phi(x_k)$ is a GP evaluation at a fixed point. Hence
    $\Phi(x_k)\sim\normal{m(x_k)}{K(x_k,x_k)}$ \cite{lian2020gaussian}. Applying
    \cref{eq: gp-realization} at $(x_k,u_k)$ shows that $\Phi(x_k)$ obeys the BL-GPK recursion
    with $z_0=\Phi(x_0)$. By induction, $z_k=\Phi(x_k)$ a.s. (a countable union of null sets).
\end{proof}

\begin{proposition}[Gaussian propagation in BL-GPK]
    \label{prop: bl-gpk}
    Consider the BL-GPK model~\cref{eq: bl-gpk model} with a deterministic input sequence
    $\{u_k\}_{k=0}^{N-1}$. Then $z_k\sim\normal{\mu_k}{V_k}$ (possibly degenerate) for all $k$, with
    \begin{equation*}
        \mu_{k+1}=\mathcal A(u_k)\mu_k+Bu_k,\quad V_{k+1}=\mathcal A(u_k)V_k\mathcal A(u_k)^\top,
    \end{equation*}
    and $\hat y_k\sim\normal{C_y\mu_k}{C_yV_kC_y^\top}$, $\hat x_k\sim\normal{C_x\mu_k}{C_xV_kC_x^\top}$.
    Under the conditions of \cref{lem:gp-bilinear}, $\mu_k=m(x_k)$ and $V_k=K(x_k,x_k)$.
\end{proposition}

\begin{proof}
    Since $u_k$ is deterministic, $\mathcal A(u_k)$ and $Bu_k$ are deterministic, and the update is an affine map of the Gaussian vector $z_k$.
    Affine maps preserve Gaussianity and give the stated moments. The outputs are linear projections of $z_k$ and the result follows by induction from $z_0\sim\normal{\mu_0}{V_0}$.
\end{proof}

\begin{corollary}
    \label{cor: jointly normal traj}
    For a deterministic input sequence, $(z_0,\ldots,z_N)$ is an affine function of $z_0$ and is therefore jointly Gaussian.
\end{corollary}

\begin{remark}
    \label{rem: input-independance}
    The deterministic input assumption in \cref{prop: bl-gpk} concerns prediction. Earlier work on GP-Koopman models and system identification also considers open-loop inputs during training and system identification \cite{lian2019LearningFeatureMaps, qin2005novel}.
\end{remark}

\begin{remark}
    \label{rem: multi-gp residual}
    By \cref{eq: gp-cond-kernel}, advancing the first argument of $K$ by one step has the same effect as left-multiplying $K(x,x')$ by $\mathcal A(u)$. With independent GP observables and strictly positive posterior variances, $K$ is diagonal and nonsingular and $\mathcal A(u)K(x,x)$ can be diagonal if and only if $\mathcal A(u)$ is diagonal. We use independent GPs for computational simplicity \cite{lian2019LearningFeatureMaps,lian2020gaussian,loya2023KoopmanOperatorBased,majumdar2026inverted}, so the learned dynamics generally approximate the lifted flow.
\end{remark}

\subsection{Linearized Surrogate for Control}
To obtain a convex optimal control problem, we linearize the BL-GPK model in \cref{eq: bl-gpk model} about $(\mu_0,u_0)$, where $\mu_0=\E{z_0}$. Let $z_{\mathrm{nom}}^+=\mathcal A(u_0)\mu_0+Bu_0$ denote the one-step prediction at this point. With $\delta z_k=z_k-\mu_0$, $\delta u_k=u_k-u_0$ and $\delta z_{k+1}^{+}=z_{k+1}-z_{\mathrm{nom}}^+$, the first-order Taylor approximation is
\begin{equation*}
    \label{eq: taylor-1 expansion}
    \delta z_{k+1}^{+}\approx (A+G(u_0))\,\delta z_k+(B+H(\mu_0))\,\delta u_k,
\end{equation*}
where $G$ and $H$ are defined by
\begin{equation}
    \label{eq: bl-terms alt}
    \begin{split}
                      & F \left(u \otimes z\right) = G(u) z = H(z) u,                                           \\
        \text{s.t.}\  & G(u) = \sum_{j=1}^{n_u} [u]_j F_j,\quad H(z) = \left[F_1 z,\, \dots,\, F_{n_u} z\right]
    \end{split}
\end{equation}
The operating point can be obtained from the current state with zero input \cite{bruder2021advantages,abtahi2026efficient}, or from previous predictions \cite{kanai2023lifted}. We choose $u_0=0$ for computational simplicity, and so $G(u_0)=0$, $F(u_0\otimes\mu_0)=0$ and $z_{\mathrm{nom}}^+=A\mu_0$. Returning to the original coordinates gives $z_{k+1}=Az_k+\bar B(\mu_0)u_k$ for the linearized bilinear GP-Koopman (GPK) model, with $\bar B(\mu_0)=B+H(\mu_0)$. In this model, $z_k$, $\mu_k$ and $V_k$ denote the surrogate state and its moments. For deterministic inputs,
\begin{subequations}
    \label{eq: lbl-gpk model}
    \begin{align}
        z_0                    & \sim \normal{\mu_0}{V_0},\quad z_k \sim \normal{\mu_k}{V_k}, \\
        \text{s.t.}\ \mu_{k+1} & = A \mu_k + \left(B + H(\mu_0)\right) u_k,                   \\
        V_{k+1}                & = A V_k A^\top,                                              \\
        \hat{y}_{k}            & = C_y z_k, \quad \hat{x}_{k} = C_x z_k
    \end{align}
\end{subequations}

\subsection{Data-driven Identification of BL-GPK Model}
For each trajectory $j=1,\ldots,n_T$ of \cref{eq: nonlin sys}, we collect $N$ transitions $(x_k^{(j)},u_k^{(j)},x_{k+1}^{(j)})$, $k=0,\ldots,N-1$. We form $\mathcal D=(X,U,X^+)$ as follows.
\begin{equation}
    \label{eq: data matrices def}
    \begin{split}
        X^{(j)}  & = [x_0^{(j)},\ldots,x_{N-1}^{(j)}],\quad X=[X^{(1)},\ldots,X^{(n_T)}], \\
        U^{(j)}  & = [u_0^{(j)},\ldots,u_{N-1}^{(j)}],\quad U=[U^{(1)},\ldots,U^{(n_T)}], \\
        X^{+(j)} & = [x_1^{(j)},\ldots,x_N^{(j)}],\quad X^+=[X^{+(1)},\ldots,X^{+(n_T)}].
    \end{split}
\end{equation}
Following our prior work \cite{majumdar2026inverted}, the one-step prediction error in the lifted space and reconstruction error in the physical space result in the problem
\begin{equation}
    \label{eq: model identification}
    \min_{\mathcal M}\; \normF{\Phi(X^+)-\mathcal M_z(X,U)}^2+\normF{X-\mathcal M_x(X,U)}^2,
\end{equation}
where $\mathcal{M}_z$ and $\mathcal{M}_x$ are shorthand for next-state lifted prediction and state reconstruction, respectively. The model $\mathcal M$ is parameterized by the GP observables $\Phi$, the bilinear realization matrices $A,B,F$ and the decoder $C_x$. For fixed $\Phi$, both regressions are linear in the matrices. We use separable nonlinear least squares \cite{golub2003separable,barligea2023generalized} to substitute their least-squares minimizers, as in our prior work \cite{majumdar2026inverted}. This leaves the reduced problem
\begin{equation}
    \label{eq: simplified minimization}
    \begin{split}
        \min_{\Phi}\; & \mathcal{L}_{\mathrm{ss}} + \mathcal{L}_{\mathrm{rec}},                                           \\
                      & \mathcal{L}_{\mathrm{ss}} \coloneq \norm{F}{\Phi(X^+) - \mathcal{A}^*(\Phi)\, \bar{\Phi}(X,U)}^2, \\
                      & \mathcal{L}_{\mathrm{rec}} = \norm{F}{X - C_x^*(\Phi)\, \Phi(X)}^2,
    \end{split}
\end{equation}
where, for fixed $\Phi$, $\mathcal{A}^* = [A^*,\, B^*,\, F^*]$ and $C_x^*$ are the least-squares minimizers with
\begin{equation}
    \label{eq: minimization mat-def}
    \begin{split}
        \bar{\Phi}(X,U)     & = \left[\Phi(X)^\top,\, U^\top,\, W^\top \right]^\top, \\
        W_{:,\,(j-1)N+k+1}  & = u_k^{(j)}\kron\Phi(x_k^{(j)}),                       \\
        \mathcal{A}^*(\Phi) & = \Phi(X^+)\, \bar{\Phi}(X,U)^\dagger,                 \\
        C_x^*(\Phi)         & = X\, \Phi(X)^\dagger.
    \end{split}
\end{equation}
Here $W_{:,q}$ is column $q$ of $W$.

As in iGPK \cite{majumdar2026inverted}, we parameterize the GP observables using a set of $p$ virtual targets for each lifted dimension, $Z\in\R^{n_z\times p}$, and GP hyperparameters $\Theta=\{\theta_i\}_{i=1}^{n_z}$. Together, these parameters determine the posterior means of the GP observables through \cref{eq: gp posterior mean}. Notably, prior mean terms informed by polynomial eDMD can be incorporated in the GP posterior \cite{rasmussen2006GaussianProcessesMachine}. In the original iGPK formulation \cite{majumdar2026inverted}, the virtual targets are optimized for fixed GP hyperparameters, followed by marginal likelihood maximization to estimate the hyperparameters. In this work, we jointly optimize $Z$ and $\Theta$, allowing both sets of parameters to be informed directly by the prediction and reconstruction errors of the BL-GPK model. Further, we introduce a multi-step prediction loss \cite{abtahi2025multi}
\begin{equation}
    \label{eq: multi-step loss}
    \mathcal L_{\mathrm{ms}}=\sum_{j=1}^{n_T}\sum_{k=1}^{N}\beta^{k-1}\normtwo{\Phi(x_k^{(j)})-\hat z_k^{(j)}}^2,
\end{equation}
where $\beta\in(0,1]$ is a discount factor with a default value of $0.9$, and $\hat z_k^{(j)}$ is the predicted lifted state. Starting from $\hat z_0^{(j)}=\Phi(x_0^{(j)})$, we propagate the recorded inputs for $k=0,\ldots,N-1$ according to
\begin{equation*}
    \hat z_{k+1}^{(j)}=A^*\hat z_k^{(j)}+B^*u_k^{(j)}+F^*\big(u_k^{(j)}\otimes\hat z_k^{(j)}\big).
\end{equation*}
Thus, the overall optimization problem is given by
\begin{equation}
    \label{eq: bl-gpk training loss}
    \min_{Z,\Theta}\ \mathcal{L},\quad  \mathcal{L}\coloneq w_1\mathcal{L}_{\mathrm{ss}} + w_2\mathcal{L}_{\mathrm{ms}} + w_3\mathcal{L}_{\mathrm{rec}},
\end{equation}
where $w_1$, $w_2$, and $w_3$ are non-negative weights. $\mathcal A^*$ and $C_x^*$ are obtained from \cref{eq: minimization mat-def}, while the multi-step loss additionally informs the optimization of the GP observables through backpropagation.

At each iteration, the Koopman matrices are recomputed using \cref{eq: minimization mat-def} for a randomly sampled mini-batch of trajectories, $\mathcal{D}_b\subseteq\mathcal{D}$. Gradients of \cref{eq: bl-gpk training loss} with respect to $Z$ and $\Theta$ are evaluated through automatic differentiation \cite{baydin2018automatic} in PyTorch \cite{paszke2019pytorch}, and the parameters are updated jointly using Adam \cite{kingma2014adam}. The parameters yielding the lowest validation loss are retained, as summarized in \cref{alg:cgpk-fit}.

For each physical state channel, we select a variance multiplier that minimizes the miscalibration area \cite{gneiting2007probabilistic} on the validation set. For a decoder $C$ and variance multipliers $a_i$, let $D_a=\operatorname{diag}(\sqrt{a_1},\ldots,\sqrt{a_{n_y}})$, where $n_y$ is the number of decoded channels. The calibrated covariance is $D_a C V_k C^\top D_a$. Thus entry $(i,j)$ is scaled by $\sqrt{a_i a_j}$, and the same rule allows a separate factor for any additional output. Calibration leaves the lifted covariance $V_k$ unchanged.

\begin{remark}[Scale degeneracy]
    In the unregularized problem, rescaling $\Phi$ by $a\in(0,1)$ and refitting the matrices scales only $\mathcal L_{\mathrm{ss}}$ by $a^2$ while leaving $\mathcal L_{\mathrm{rec}}$ unchanged. Augmenting the lift with fixed state coordinates prevents this uniform shrinkage.
\end{remark}

\begin{remark}
    For systems with $y\neq x$, the optimization problem can be extended to learn the output mapping, $C_y$, from the observed tuple $(Y,X)$. Systems without measured or estimated outputs are not considered here.
\end{remark}

\begin{algorithm}[t]
    \caption{BL-GPK Model Identification}
    \label{alg:cgpk-fit}
    \begin{algorithmic}

        \State \textbf{Input:} Training and validation         data $\mathcal{D}=(X,U,X^+)$ and $\mathcal{D}_v$, GP centers $X_0$, number of observables $n_z$, GP prior kernels $k^i(\cdot,\cdot\mid\theta_i)$, loss weights $w_1,w_2,w_3$, discount factor $\beta$, number of iterations $J$ and epochs $E_{\max}$

        \State \textbf{Initialize:} Virtual targets $Z$, GP hyperparameters $\Theta$ and $\mathcal{L}_v^*\gets\infty$

        \Statex \texttt{Optimize GP Observables:}

        \For{$E=1$ to $E_{\max}$}
        \For{$j=1$ to $J$}

        \State Compute $A,B,F,C_x$
        $\gets$ Eq.~\eqref{eq: minimization mat-def}

        \State Evaluate Cost: $\mathcal{L}_b(Z,\Theta\mid\mathcal{D}_b)$ $\gets$ Eq.~\eqref{eq: bl-gpk training loss}

        \State Calculate $\nabla_{Z,\Theta}\mathcal{L}_b$ $\gets$ Backpropagation

        \State Update: $(Z,\Theta)\gets\mathrm{Adam} (Z,\Theta,\nabla_{Z,\Theta}\mathcal{L}_b)$

        \EndFor

        \State Compute $A,B,F,C_x$ using $\mathcal{D}$
        \State Evaluate validation cost $\mathcal{L}_v$ using $\mathcal{D}_v$

        \If{$\mathcal{L}_v<\mathcal{L}_v^*$}

        \State $(Z^*,\Theta^*)\gets(Z,\Theta)$ and $\mathcal{L}_v^*\gets\mathcal{L}_v$

        \EndIf

        \EndFor

        \Statex \texttt{Compute BL-GPK Matrices:}

        \State Construct $\Phi^*$ using $Z^*,\Theta^*$
        \State $A^*,B^*,F^*,C_x^* \gets$ Eq.~\eqref{eq: minimization mat-def} using $\mathcal{D}$

        \State \Return $A^*,B^*,F^*,C_x^*,\Phi^*$

    \end{algorithmic}
\end{algorithm}

\section{Stochastic Model Predictive Control with GP-Koopman Models}
\label{sec: gpk-smpc}

\subsection{GPK-SMPC Formulation}
\label{sec: smpc formulation}
The stochastic model predictive control problem for the GPK model (\cref{eq: lbl-gpk model}) evaluated using the state measurement, $x_k$, at sampling instant $k$, with affine lifted state feedback, can be defined following standard formulations \cite{mesbah2016stochastic}
\begin{subequations}
    \label{eq: lbl-gpk-smpc problem}
    \begin{align}
        \min_{\mathbf{v}_k}\  & \E{\sum_{i=0}^{N} \norm{Q}{x_{i|k} - x_{ref}}^2
                                    + \sum_{i=0}^{N-1}\norm{R}{u_{i|k}}^2}              \\
        \text{s.t.}\          & z_{i+1|k} = A z_{i|k} + \overline{B}(\mu_k) u_{i|k},        \\
                              & u_{i|k} = L z_{i|k} + v_{i|k}, \label{subeq: affine policy} \\
                              & x_{i|k} = C_x z_{i|k},                                      \\
                              & \Prob{H_j x_{i|k} \le h_j} \ge 1-\beta_j,\ j\in[1,n_c],     \\
                              & \Prob{D_l u_{i|k} \le d_l} \ge 1-\beta^u_l,\ l\in[1,n_d],   \\
                              & z_{0|k} = z_k \sim \normal{\mu_k}{V_k},\quad i=0,\dots,N-1,
    \end{align}
\end{subequations}
where $\norm{A}{a} \coloneq \sqrt{a^\top A a}$ denotes the weighted norm of the vector $a$ for $A\succ0$ (or a semi-norm for $A\succeq0$) so that $\norm{A}{a}^2=a^\top A a$ and $z_k=\Phi(x_k)$ is the normally distributed lifted posterior prediction from the GP Observables. The tracking cost uses $x_{i|k}=C_x z_{i|k}$ through stage $N$. The state and input constraints apply at stages $0,\ldots,N-1$. We use $n_d$ for the number of input constraint rows. For the state and input constraints, the risk tolerances are $\beta_j,\,\beta_l^u\in(0,\,0.5)$, respectively, while vectors $H_j$ and $D_l$, and scalars $h_j$ and $d_l$, define the polytopic constraint sets $\mathbb{X}$ and $\mathbb{U}$ for the states and inputs, respectively. $Q$ and $R$ are the positive semi-definite (PSD) state and control weighting matrices.

The controller optimizes the offsets $\mathbf v_k=(v_{0|k},\ldots,v_{N-1|k})$ in \cref{subeq: affine policy}, where $L$ is a common stabilizing feedback gain that is computed offline. We define $A_L(\mu)=A+\bar B(\mu)L$ and the mean input $\bar u_{i|k}=L\mu_{i|k}+v_{i|k}$. We split the lifted states, $z_{i|k}$, into a deterministic part, $\mu_{i|k}$, and a zero-mean Gaussian error term, $\eta_{i|k}\sim\normal{0}{V_{i|k}}$
\begin{equation}
    \label{eq: smpc z-split}
    z_{i|k} = \mu_{i|k} + \eta_{i|k}.
\end{equation}
With $\mu_{0|k}=\mu_k$ and $V_{0|k}=V_k$, the affine policy gives
\begin{align}
    \mu_{i+1|k} & = A_L(\mu_k) \mu_{i|k} + \overline{B}_k v_{i|k}, \label{eq: smpc mean} \\
    V_{i+1|k}   & = A_L(\mu_k)V_{i|k}A_L(\mu_k)^\top. \label{eq: smpc covariance}
\end{align}
Note that the covariance recursion is independent of $\mathbf v_k$. The covariance terms in the expected quadratic cost are therefore constant during each solve, and only the cost of the predicted means affects the optimizer. Since $z_{i|k}$ follows a Gaussian distribution, the chance constraints are equivalent to
\begin{subequations}
    \label{eq: det-smpc equiv}
    \begin{align}
        H_j C_x \mu_{i|k}      & \leq h_j - \gamma_j \sigma_{j,i|k},     \\
        D_l \overline{u}_{i|k} & \leq d_l - \gamma^u_l \sigma^u_{l,i|k},
    \end{align}
\end{subequations}
where the standard deviations are defined as $\sigma_{j,i|k}=\left\|V_{i|k}^{1/2}C_x^\top H_j^\top\right\|_2$ and $\sigma^u_{l,i|k}=\left\|V_{i|k}^{1/2}L^\top D_l^\top\right\|_2$, and $\gamma_j = \text{CDF}^{-1}(1 - \beta_j)$ and $\gamma^u_l = \text{CDF}^{-1}(1 - \beta^u_l)$ are obtained from the inverse cumulative distribution function (CDF) of the standard normal distribution \cite{mesbah2016stochastic}.
\begin{remark}
    The input, $u_{i|k}$, follows a Gaussian distribution, $\normal{L\mu_{i|k} + v_{i|k}}{L V_{i|k} L^\top}$, due to the stabilizing parameterization in \cref{subeq: affine policy}, leading to the chance constraints on the input. However, the plant only receives the mean $\overline{u}^*_{0|k} = L \mu_k + v^*_{0|k}$, which satisfies $D u \leq d$. Here, $L$ shapes the predicted covariance and the constraint tightening, and does not inject any randomness into the applied input.
\end{remark}

Since we use a linearized surrogate of the bilinear model (\cref{eq: lbl-gpk model}), the input matrix changes between time steps. We now examine how this affects the feasibility of the problem.

\subsection{Prediction Error Analysis}
\label{sec: smpc prediction error}
We follow the shifted-sequence argument of \cite{mayne2000constrained} and its application to existing Koopman MPC \cite{zhang2022robust}. However, here the new measurement changes both the initial lifted mean and the frozen input matrix. We denote the optimal plan at $k$ by $^*$, and let $v_s$ be the terminal offset designed in \cref{subsec: smpc tightening}. Extending the solution by $v^*_{N|k}\coloneq v_s$ gives $\overline{u}^*_{N|k} = L \mu^*_{N|k} + v_s$, and $\mu^*_{N+1|k} = A_L(\mu_k)\mu^*_{N|k} + \overline{B}_k v_s$.

\emph{Candidate.} Take the shifted decision sequence $\tilde v_{i|k+1}:=v^*_{i+1|k}$ for $i=0,\dots,N-1$, so the last entry is $v_s$. Let $\tilde\mu_{i|k+1}$ be its prediction from $\mu_{k+1}$ under $A_L(\mu_{k+1})$ and $\bar B_{k+1}$, and let $e_i:=\tilde\mu_{i|k+1}-\mu^*_{i+1|k}$. The candidate mean inputs are then $\tilde u_{i|k+1}=L\tilde\mu_{i|k+1}+\tilde v_{i|k+1}=\bar u^*_{i+1|k}+Le_i$.

At $i=0$, $e_0=m(x_{k+1})-\mu^*_{1|k}$ measures how much the new measurement changes the predicted mean. The random error $\eta_{1|k}=z_{1|k}-\mu^*_{1|k}$ describes uncertainty around that mean within the original solve. We bound the initial prediction error using the following assumptions on the operating region and the one-step lifted residual.
\begin{assumption}[Compact operating region]
    \label{asmp: operating region}
    Let $\mathbb{X}\subset\R^{n_x}$ be compact. The GP posterior mean $m$ and covariance diagonal map $x\mapsto K(x,x)$ are continuous on $\mathbb{X}$. Thus, a compact polytope
    \begin{equation}
        \overline{\mathcal{M}} \coloneq \operatorname{conv}\{\mu^{(1)},\dots,\mu^{(n_a)}\},
    \end{equation}
    is available such that $m(\mathbb{X})\subseteq\overline{\mathcal{M}}$.
\end{assumption}

\begin{assumption}[Bounded one-step residual]
    \label{asmp: bounded residual}
    For any $x_k\in\mathbb X$ and $u_k\in\mathbb U$ such that $x_{k+1}\in\mathbb X$, define the one-step lifted residual, $w(x,u) \coloneq m(x_{k+1})-Am(x_k)-\bar B(m(x_k))u_k$. There exists a known constant $\omega\geq0$ such that
    \begin{equation}
        \|w(x_k,\,u_k)\|_2\leq\omega,\quad \forall\ x_k,\,x_{k+1}\in\mathbb{X},\, u_k\in\mathbb{U}.
    \end{equation}
\end{assumption}

\begin{remark}
    In practice, we estimate the lifted residual bound from held-out transitions with $x_k,x_{k+1}\in\mathbb X$ and $u_k\in\mathbb U$, as motivated by related work in robust SMPC \cite{kim2025KSMPCKoopmanOperatorBased}.
\end{remark}

\emph{First step error.} From \cref{eq: bl-terms alt}, we have $\mu^*_{1|k}=A\mu_k+\bar B_ku_k=\mathcal A(u_k)\mu_k+Bu_k$. For $x_k,x_{k+1}\in\mathbb X$ and $u_k\in\mathbb U$, the initial prediction error is $e_0=\mu_{k+1}-\mu^*_{1|k}=w(x_k,u_k)$.

\emph{Prediction error propagation.} Defining $\Delta\mu_k\coloneq\mu_{k+1}-\mu_k$, we have $\bar B_{k+1}-\bar B_k=H(\Delta\mu_k)$ and $A_L(\mu_{k+1})-A_L(\mu_k)=H(\Delta\mu_k)L$. Subtracting the two predictions gives
\begin{equation}
    \label{eq: smpc shift dynamics}
    \begin{aligned}
        e_0     & = w(x_k,u_k),                                          \\
        e_{i+1} & = A_L(\mu_{k+1})\,e_i+H(\Delta\mu_k)\,\bar u^*_{i+1|k}
    \end{aligned}
\end{equation}
For $i=0,\ldots,N-1$, the first term propagates the existing error. The second captures the change in the effect of the same input when $\bar B_k$ is replaced by $\bar B_{k+1}$. We choose a common feedback gain $L$ and a common Lyapunov matrix $P$ so that the propagated error is bounded by $\lambda\|e_i\|_P$, with a common contraction factor $\lambda<1$ for every admissible freezing point.

\begin{lemma}[Common Feedback Gain]
    \label{lem: stab fdbk}
    Let $\lambda\in(0,1)$, $Y=Y^\top \succ 0$ and $Z$ satisfy
    \begin{equation}
        \label{eq: stab fdbk LMI}
        \begin{bmatrix}
            \lambda^2 Y                   & \left(AY + \overline{B}(\mu^{(a)})Z\right)^\top \\
            AY + \overline{B}(\mu^{(a)})Z & Y
        \end{bmatrix} \succeq 0,
    \end{equation}
    for $a = 1,\,\dots,\,n_a$. Let $P\coloneq Y^{-1}$ and $L\coloneq ZY^{-1}$. Then, for all $\mu\in \overline{\mathcal{M}}$, the following properties hold.
    \renewcommand{\labelenumi}{(\alph{enumi})}
    \begin{enumerate}
        \item $A_L(\mu)$ is Schur stable, and $\|A_L(\mu)e\|_P\leq\lambda\|e\|_P$ for every $e\in\R^{n_z}$.
        \item $V \preceq s P^{-1}$ implies $A_L(\mu) V A_L(\mu)^\top \preceq \lambda^2 s P^{-1} \preceq s P^{-1}$ for every $s \geq 0$.
    \end{enumerate}
\end{lemma}

\begin{proof}
    Let $M(\mu)$ denote the matrix in \cref{eq: stab fdbk LMI} evaluated at $\mu$.
    $M(\mu)$ is affine in $\mu$, because $\overline{B}(\mu)$ is affine in $\mu$.
    Let $\mu = \sum_{a} \theta_a \mu^{(a)}$, with $\theta_a\geq0$ and $\sum_a \theta_a =1.$
    Then, $M(\mu) = \sum_a \theta_a M(\mu^{(a)}) \succeq0$, since a convex combination of positive semidefinite matrices is positive semidefinite \cite{vandenberghe2004convex}.

    Now, note that the off-diagonal blocks of $M(\mu)$ can be written as $AY + \overline{B}(\mu) Z = AY + \overline{B}(\mu) L Y = A_L(\mu) Y$.
    Further, since both the diagonal blocks of $M(\mu)$ are positive definite, $M(\mu) \succeq 0$ is equivalent to either Schur complement being positive semi-definite \cite{boyd1994linear}, i.e.,
    \begin{subequations}
        \label{eq: schur complements of LMI}
        \begin{align}
            \lambda^2 Y - \left(A_L(\mu) Y\right)^\top Y^{-1} A_L(\mu) Y    & \succeq 0 \label{eq: LMI-schur 1} \\
            Y - A_L(\mu) Y \lambda^{-2} Y^{-1} \left(A_L(\mu) Y\right)^\top & \succeq 0 \label{eq: LMI-schur 2}
        \end{align}
    \end{subequations}
    \renewcommand{\labelenumi}{(\alph{enumi})}
    \begin{enumerate}
        \item Using $P=Y^{-1}$ in \cref{eq: LMI-schur 1} leads to $A_L(\mu)^\top P A_L(\mu) \preceq \lambda^2 P$. Hence, $\left\|A_L(\mu) e\right\|_P^2=e^\top A_L(\mu)^\top P A_L(\mu) e \leq \lambda^2 \|e\|_P^2$ and thus, the ellipsoids $\{e:\|e\|_P\leq c\}$ are $\lambda$-contractive \cite{blanchini1999set}. Since $\lambda<1$, this also establishes Schur stability.
        \item Similarly, \cref{eq: LMI-schur 2} leads to $A_L(\mu)P^{-1} A_L(\mu)^\top \preceq \lambda^2 P^{-1}$. If $V\preceq sP^{-1}$, we get $A_L(\mu) V A_L(\mu)^\top \preceq s A_L(\mu) P^{-1} A_L(\mu)^\top \preceq \lambda^2 s P^{-1}$.
    \end{enumerate}
\end{proof}

The appendix describes the offline gain computation. With $P$ fixed, define the \emph{initial prediction error bound} $\bar r$ and the \emph{model-update mismatch bound} $g$ by
\begin{equation}
    \label{eq: smpc initial error}
    \bar{r} \coloneq \lambda_{\text{max}}(P^{1/2})\omega,
\end{equation}
\begin{equation}
    \label{eq: stab fdbk - g}
    g \coloneq \max_{v,\,a,\,b} \left\|F(u^{(v)} \kron \left(\mu^{(a)} - \mu^{(b)}\right))\right\|_P
\end{equation}
Here $u^{(v)}$ ranges over the vertices of the input polytope $\mathbb U$, and $\mu^{(a)},\mu^{(b)}$ range over the vertices of $\overline{\mathcal M}$. By \cref{asmp: bounded residual}, $\norm{P}{w(x,u)} \leq \bar{r}$. For all $\mu,\mu'\in\overline{\mathcal M}$ and $u\in\mathbb U$, we also have $\|H(\mu-\mu')u\|_P\leq g$. Since $H(\delta)u=F(u\otimes\delta)$ from \cref{eq: bl-terms alt}, the map $(u,\delta)\mapsto\|H(\delta)u\|_P$ is the norm of a bilinear function, and so is convex in each argument independently. Here $\delta=\mu-\mu'$ lies in the polytope $\bar{\mathcal M}+(-\bar{\mathcal M})=\operatorname{conv}\{\mu^{(a)}-\mu^{(b)}\}$, and $u$ lies in the polytope $\mathbb U$. A convex function attains its maximum over a polytope at a vertex \cite{bertsekas2009convex}. Thus, maximizing first over $u$ with $\delta$ fixed, and then over $\delta$ with $u=u^{(v)}$ fixed, shows that the maximum is attained at a pair $(u^{(v)},\mu^{(a)}-\mu^{(b)})$, giving \cref{eq: stab fdbk - g}.

We propagate the \emph{prediction error radius}, $\rho_i$, using a scalar recursion, as in contraction-based tube MPC \cite{kohler2020computationally}. Here the additive term $g$ comes from updating the frozen model.
\begin{equation}
    \label{eq: smpc radius}
    \rho_0=\bar r,\qquad \rho_{i+1}=\lambda\rho_i+g.
\end{equation}

\begin{lemma}[Bounded Successive Prediction Errors]
    \label{lem: smpc shift bound}
    Under \cref{asmp: operating region,asmp: bounded residual,lem: stab fdbk}, suppose $x_k,\,x_{k+1}\in\mathbb X$, $u_k=\bar u^*_{0|k}$ is applied, and $\bar u^*_{i|k}\in\mathbb U$ for $i=0,\ldots,N$, including the appended input. Then $\|e_i\|_P\leq\rho_i$ for $i=0,\ldots,N$.
\end{lemma}

\begin{proof}
    Since $x_k,\,x_{k+1}\in\mathbb X$ and $u_k\in\mathbb U$, \cref{asmp: bounded residual,eq: smpc initial error,eq: smpc shift dynamics} give $\|\mu_{k+1}-\mu^*_{1|k}\|_P\le\bar r$.
    By \cref{asmp: operating region}, $\mu_k,\mu_{k+1}\in\bar{\mathcal M}$.
    Applying \cref{lem: stab fdbk}(a) and the bound $g$ to \cref{eq: smpc shift dynamics} gives $\|e_{i+1}\|_P\le\lambda\|e_i\|_P+g$. Since $\|e_0\|_P\le\bar r=\rho_0$ and $\rho_{i+1}=\lambda\rho_i+g$, induction gives $\|e_i\|_P\le\rho_i$ for $i=0,\dots,N$.
\end{proof}

\subsection{Constraint Tightening and Terminal Set Design}
\label{subsec: smpc tightening}
\begin{figure}[hbt]
    \centering
    \includegraphics[width=\columnwidth]{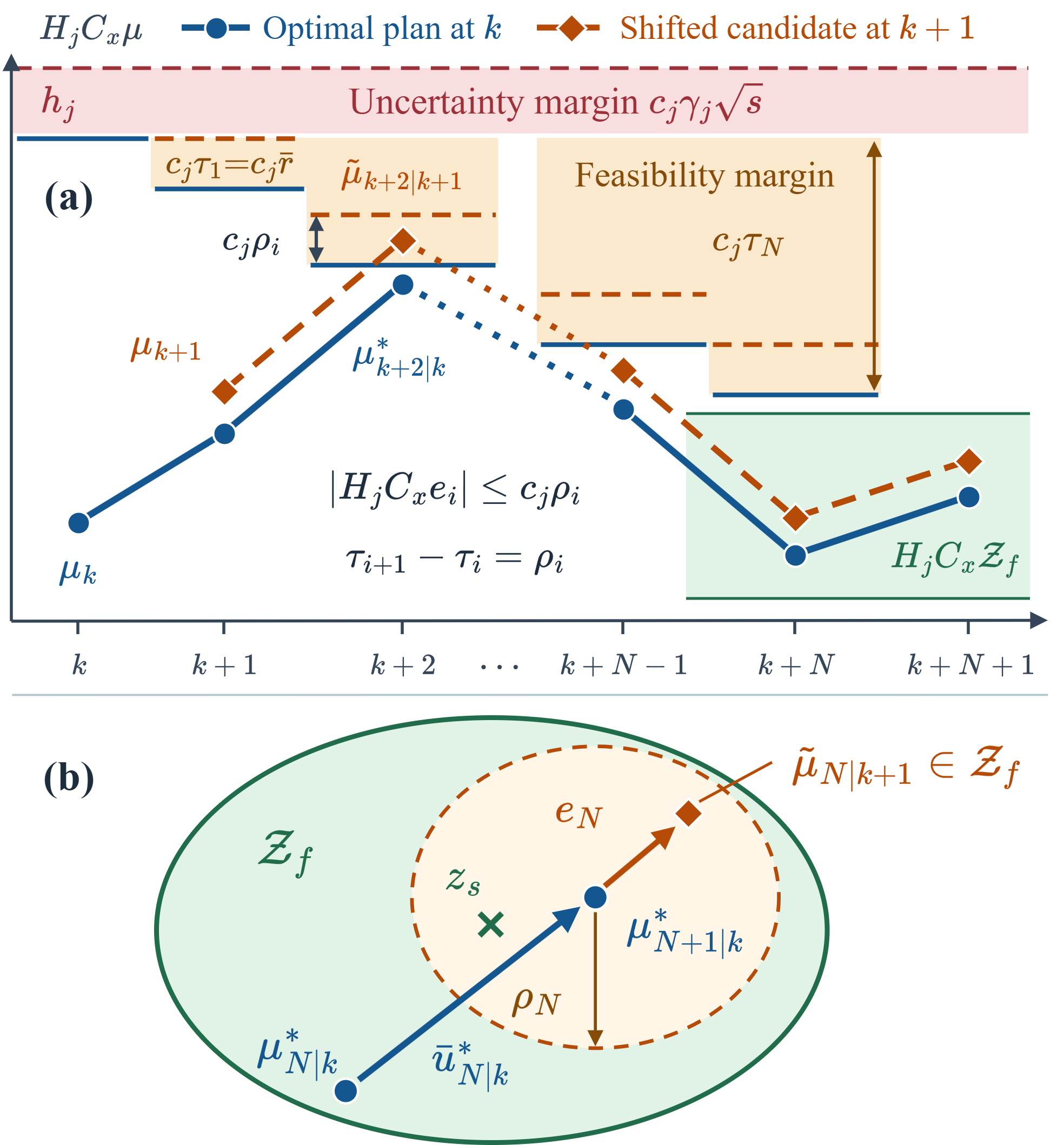}
    \caption{Conceptual illustration of different components of (a) constraint tightening over the shifted horizon and (b) the terminal set. In (b), the blue arrow indicates predicted state transition due to the terminal control input, $\bar{u}^*_{N|k}$, while $e_N$ denotes the discrepancy between the extended prediction and the shifted candidate.}
    \label{fig: rf-tube-n-terminal-set}
\end{figure}
We now convert the prediction error radius into the margin required for each state and input constraint. For fixed $P$ and $L$, we define the constants
\begin{equation}
    \label{eq: def constraint limit constants}
    \begin{split}
        s & \coloneq \max_{x\in\mathbb{X}} \lambda_{\text{max}}\left(P^{1/2} K(x,x) P^{1/2}\right),                   \\
          & c_j \coloneq \norm{2}{P^{-1/2} C_x^\top H_j^\top},\quad c^u_l \coloneq \norm{2}{P^{-1/2} L^\top D_l^\top}
    \end{split}
\end{equation}
where $c_j$ and $c^u_l$ are \emph{constraint sensitivity coefficients}. Thus, $|H_j C_x e| \leq c_j \norm{P}{e}$ and $|D_l L e| \leq c^u_l \norm{P}{e}$. The \emph{uniform covariance bound} $s$ accounts for the reset of $V_{0|k}$ at each measurement. Even when the covariance contracts along the current horizon, $K(x_{k+1},x_{k+1})$ can exceed the previously predicted $V_{1|k}$.
\begin{corollary}[Uniform Covariance Bound]
    \label{cor: uniform cov bounds}
    At each update $k$ with $x_k\in\mathbb X$, the predicted covariance satisfies $V_{i|k}\preceq sP^{-1}$ for all $i\geq0$. Hence,
    \begin{equation}
        \sigma_{j, i|k} \leq \sqrt{s} c_j,\quad \sigma^u_{l,\,i|k} \leq \sqrt{s} c^u_l
    \end{equation}
\end{corollary}

\begin{proof}
    For all $x_k \in \mathbb{X}$, $V_k = K(x_k,x_k)\preceq s P^{-1}$ by \cref{eq: def constraint limit constants}.
    Applying \cref{lem: stab fdbk}(b) $i$ times, gives $V_{i|k} \preceq sP^{-1}$.
    For any vector $a\in\R^{n_z}$,
    \begin{equation*}
        \norm{2}{V_{i|k}^{1/2}a}^2 = a^\top V_{i|k}a \leq s a^\top P^{-1}a = s \norm{2}{P^{-1/2}a}^2
    \end{equation*}
    Setting $a$ to $C_x^\top H_j^\top$ and $L^\top D_l^\top$, we get the relations $\sigma_{j, i|k} \leq \sqrt{s} c_j$, and $\sigma^u_{l,\,i|k} \leq \sqrt{s} c^u_l$, respectively.
\end{proof}

We use tube-based constraint tightening \cite{mayne2005robust} and restrict the constraints stage by stage \cite{chisci2001systems}, as shown in \cref{fig: rf-tube-n-terminal-set}(a). When old stage $i+1$ becomes the new stage $i$, the state constraint row can increase by $c_j\rho_i$ and the input row by $c_l^u\rho_i$. We therefore choose the \emph{accumulated tightening} $\tau_i$ so that the difference between consecutive margins covers one shift.
\begin{equation}
    \label{eq: smpc tightening increment}
    \tau_0=0,\qquad \tau_{i+1}-\tau_i=\rho_i
\end{equation}
Together with \cref{eq: smpc radius}, this gives
\begin{equation}
    \label{eq: def tightened tube}
    \begin{split}
        \rho_i & = \lambda^i \bar{r} + g \frac{1-\lambda^i}{1-\lambda},                                                                                     \\
        \tau_i & \coloneq \sum_{t=0}^{i-1}\rho_t = \bar{r}\frac{1-\lambda^i}{1-\lambda} + \frac{g}{1-\lambda}\left(i - \frac{1-\lambda^i}{1-\lambda}\right)
    \end{split}
\end{equation}
For state constraint row $j$, the \emph{uncertainty-based tightening} $c_j\gamma_j\sqrt{s}$ covers the Gaussian quantile at every update as shown by the shaded red band in \cref{fig: rf-tube-n-terminal-set}(a). The \emph{feasibility-based tightening} $c_j\tau_i$ reserves the additional margin needed to accommodate the shifted plan and is shown in shaded yellow in \cref{fig: rf-tube-n-terminal-set}. The corresponding input margins are $c_l^u\gamma_l^u\sqrt{s}$ and $c_l^u\tau_i$.

\emph{Terminal control law.} At the end of the horizon, we need one more admissible input and a successor that remains in the terminal set as shown in \cref{fig: rf-tube-n-terminal-set}(b). Let ($z_s,\,u_s$) satisfy $C_x z_s=x_{ref}$, and set $v_s\coloneq u_s - L z_s$. The terminal law is $L\mu+v_s=u_s+L(\mu-z_s)$. Let $\alpha$ denote the \emph{terminal set radius}. We define the ellipsoid and the \emph{terminal equilibrium mismatch bound} $\bar{o}$ by
\begin{equation}
    \begin{aligned}
        \Z_f    & \coloneq \left\{\mu:\norm{P}{\mu - z_s}\leq \alpha\right\},        \\
        \bar{o} & \coloneq \max_{a} \norm{P}{(A-I)z_s + \overline{B}(\mu^{(a)})u_s}.
    \end{aligned}
\end{equation}
where $\bar{o}$ measures the largest such displacement in the $P$-norm over the points $\mu^{(a)}$ with $u_s$ fixed. $u_s$ is also used as the fallback input whenever the MPC is infeasible.

For positive constraint sensitivity coefficients, define the \emph{available constraint margin} $C$ as the smallest normalized margin at $(z_s,u_s)$ after uncertainty-based tightening,
\begin{equation}
    \label{eq: smpc available margin}
    \begin{aligned}
        C\coloneq \min\bigg\{ &
        \min_j\left[\frac{h_j - H_j C_x z_s}{c_j} - \gamma_j \sqrt{s}\right],                                \\
                              & \min_l\left[\frac{d_l - D_l u_s}{c^u_l} - \gamma^u_l \sqrt{s}\right]\bigg\}.
    \end{aligned}
\end{equation}
We ensure terminal admissibility by requiring $\alpha+\tau_N\leq C$. To ensure robust terminal invariance \cite{blanchini1999set}, we require $\lambda\alpha+\bar o+\rho_N\leq\alpha$. Thus the constraints impose an upper bound on the radius, while the two mismatches impose a lower bound.

\begin{proposition}[Terminal Set]
    \label{prop: terminal set}
    With $\rho_N$ and $\tau_N$ from \cref{eq: def tightened tube}, and $c_j,\,c^u_l\neq0$, suppose
    \begin{equation}
        \frac{\bar{o} + \rho_N}{1-\lambda} \leq \alpha \leq C - \tau_N.
    \end{equation}
    Then, for all $\mu \in \Z_f$, we have the following properties:
    \renewcommand{\labelenumi}{(T\arabic{enumi})}
    \begin{enumerate}
        \item \emph{Terminal admissibility.} $H_j C_x \mu \leq h_j - c_j \left(\gamma_j\sqrt{s} + \tau_N\right)$ and $D_l\left(L \mu + v_s\right) \leq d_l - c^u_l \left(\gamma^u_l\sqrt{s} + \tau_N\right)$.
        \item \emph{Robust terminal invariance.} $A_L(\mu')\mu + \overline{B}(\mu') v_s + e \in \Z_f$ for all $\mu'\in\overline{\mathcal{M}}$ and all $\norm{P}{e}\leq \rho_N$.
    \end{enumerate}
\end{proposition}
\vspace{1mm}
\begin{proof}
    (T1) follows from $H_j C_x \mu \leq H_j C_x z_s + c_j \alpha$ and $D_l (L\mu + v_s)= D_l u_s + D_l L (\mu - z_s) \leq D_l u_s + c^u_l \alpha$.\\
    For (T2), note that $A_L (\mu') \mu + \overline{B}(\mu')v_s - z_s = A_L(\mu')(\mu - z_s) + [(A-I)z_s + \overline{B}(\mu')u_s]$. The bracket is affine in $\mu'$ and thus its $P$-norm is at most $\overline{o}$ on $\overline{\mathcal{M}}$. By \cref{lem: stab fdbk}(a), the total $P$-norm is at most $\lambda \alpha + \overline{o} + \rho_N \leq \alpha$, thus proving (T2).
\end{proof}

\begin{corollary}[Admissible Prediction Horizons]
    \label{cor: horizon condition}
    Under \cref{prop: terminal set} with $\lambda<1$ and $c_j,\,c^u_l>0$, a feasible $\alpha$ exists if and only if
    \begin{equation}
        \label{eq: horizon condition}
        \bar{o} + \bar{r} + N g \leq (1-\lambda)\, C.
    \end{equation}
    For $g>0$, this gives $N\leq N_{\max}$, where the \emph{maximum certifiable horizon} is
    \begin{equation*}
        N_{\max} \coloneq \left\lfloor \frac{(1-\lambda)C - \bar{o} - \bar{r}}{g} \right\rfloor.
    \end{equation*}
\end{corollary}

\begin{proof}
    From Eq.~\eqref{eq: def tightened tube}, $\tau_N + (\bar{o}+\rho_N)/(1-\lambda) = (\bar{o}+\bar{r}+Ng)/(1-\lambda)$, so the $\alpha$-interval $\left[(\bar{o}+\rho_N)/(1-\lambda),\, C-\tau_N\right]$ is non-empty if and only if Eq.~\eqref{eq: horizon condition} holds.
\end{proof}
Hence the tube and terminal back-offs together consume $(\bar{o}+\bar{r}+Ng)/(1-\lambda)$ of the normalized margin. Each step of horizon costs $g/(1-\lambda)$, while the chance back-off enters only through $C$.

\subsection{Recursively Feasible GPK-SMPC}
\label{sec: smpc recursive feasibility}
While the gain, cosntraint margins, and terminal set are calculated offline, we evaluate $\mu_k=m(x_k)$ and $\bar{B}_k=\bar{B}(\mu_k)$ at every timestep and solve the following tightened problem defined as
\begin{subequations}
    \label{eq: tightened problem}
    \begin{align}
        \mathcal{P}(\mu_k) & : \min_{\mathbf{v}_k} \sum_{i=0}^{N} \norm{Q}{C_x \mu_{i|k} - x_{ref}}^2 + \sum_{i=0}^{N-1}\norm{R}{\overline{u}_{i|k}}^2 \\
        \text{s.t.}        & \ \mu_{i+1|k} = A_L(\mu_k)\mu_{i|k} + \overline{B}_k v_{i|k}, \label{subeq: model - TP}                                   \\
                           & \ H_j C_x \mu_{i|k} \leq h_j - c_j \left(\gamma_j\sqrt{s} + \tau_i\right),\label{subeq: state constraint - TP}            \\
                           & \ D_l \bar{u}_{i|k} \leq d_l - c^u_l \left(\gamma^u_l\sqrt{s} + \tau_i\right),\label{subeq: input constraint - TP}        \\
                           & \ \mu_{N|k} \in \Z_f, \label{subeq: terminal ellipsoid - TP}                                                              \\
                           & \ \mu_{0|k} = \mu_k,\quad i = 0,\,\dots,\,N-1.
    \end{align}
\end{subequations}
Here, the terminal ellipsoid, $\Z_f$, makes \cref{eq: tightened problem} a convex quadratically constraied quadratic program (QCQP), which can be solved as a second-order cone program (SOCP) \cite{vandenberghe2004convex}. Define the one-step state prediction and the set of state--input pairs satisfying the first-step tightening by
\begin{align*}
     & \hat x^+(x,u) \coloneq C_x\big(Am(x)+\bar B(m(x))u\big),                      \\
     & \mathbb X_1 \coloneq \big\{(x,u)\in\mathbb X\times\mathbb U \,\big|           \\
     & \quad H_j\hat x^+(x,u)\leq h_j-c_j(\gamma_j\sqrt{s}+\bar r)\ \forall j\big\}.
\end{align*}
Here $\tau_1=\rho_0=\bar r$. Membership in $\mathbb X_1$ can be checked without knowing $f_d(x,u)$.

\begin{assumption}[Bounded one-step state prediction error]
    \label{asmp: state prediction error}
    For each state constraint row $j$, there exists a known constant $\epsilon_j\geq0$ such that
    \begin{equation*}
        H_j\big(f_d(x,u)-\hat x^+(x,u)\big)\leq\epsilon_j
        \quad \forall (x,u)\in\mathbb X_1.
    \end{equation*}
\end{assumption}

\begin{theorem}[Recursive Feasibility]
    \label{thm: recursive feasibility}
    Under exact state feedback and fixed constraints, let \cref{asmp: operating region,asmp: bounded residual,asmp: state prediction error} hold, let $(P,\,L,\,\lambda)$ satisfy \cref{lem: stab fdbk}, and let $\Z_f$ satisfy \cref{prop: terminal set}. Suppose $N\geq1$ and the first-step margins satisfy
    \begin{equation}
        \label{eq: physical first step margin}
        \epsilon_j\leq c_j(\gamma_j\sqrt{s}+\bar r),\qquad j=1,\ldots,n_c.
    \end{equation}
    If $x_0\in\mathbb X$, $\mathcal{P}(\mu_0)$ is feasible, and the mean input $u_k = \overline{u}^*_{0|k}=L \mu_k + v^*_{0|k}$ is applied at every step, then $x_k\in\mathbb X$, $u_k\in\mathbb U$, and $\mathcal{P}(\mu_k)$ is feasible for all $k\geq0$.
\end{theorem}

\begin{proof}
    Let $x_k\in\mathbb X$ and let the tightened problem $\mathcal{P}(\mu_k)$ be feasible at step $k$, with optimal decision variables $\{v^*_{i|k}\}$, lifted means $\{\mu^*_{i|k}\}$, and mean inputs $\{\overline{u}^*_{i|k}\}$.

    \emph{Plant constraint satisfaction.} By \cref{subeq: input constraint - TP}, $u_k=\bar u^*_{0|k}\in\mathbb U$. Since $\hat x^+(x_k,u_k)=C_x\mu^*_{1|k}$, the stage-$1$ constraint in \cref{subeq: state constraint - TP} for $N\geq2$, or terminal admissibility (T1) for $N=1$, gives $(x_k,u_k)\in\mathbb X_1$. By \cref{asmp: state prediction error,eq: physical first step margin}, for every $j$,
    \begin{align*}
        H_jx_{k+1} \leq H_j C_x\mu^*_{1|k}+\epsilon_j \leq h_j-c_j(\gamma_j\sqrt{s}+\bar r)+\epsilon_j
        \leq h_j.
    \end{align*}
    Thus $x_{k+1}\in\mathbb X$, and \cref{asmp: bounded residual} applies to the realized transition.

    \emph{Shift and extend.} Append $v_s$ and take the shifted offsets from \cref{sec: smpc prediction error}. Starting at $\mu_{k+1}$, propagate them with the updated matrix $\bar B_{k+1}$.

    \emph{Prediction errors.} The nonnegative input margins in \cref{subeq: input constraint - TP} give $\bar u^*_{i|k}\in\mathbb U$ for $0\leq i<N$. Terminal admissibility (T1) gives the same inclusion for $\bar u^*_{N|k}$. \cref{lem: smpc shift bound} therefore gives $\|e_i\|_P\leq\rho_i$ through $i=N$.

    \emph{Constraints.} For $i\le N-2$, apply \cref{eq: tightened problem} at stage $i+1$ of $\mathcal P(\mu_k)$. For $i=N-1$, apply (T1) at $\mu^*_{N|k}\in\mathcal Z_f$. Since $\tau_{i+1}=\tau_i+\rho_i$,
    \begin{align*}
        H_j C_x \tilde{\mu}_{i|k+1}
         & \le h_j-c_j(\gamma_j\sqrt s+\tau_{i+1})+c_j\rho_i \\
         & = h_j-c_j(\gamma_j\sqrt s+\tau_i)
    \end{align*}
    and $D_\ell\tilde u_{i|k+1}$ follows similarly.\\
    \emph{Terminal constraint.} Finally, $\tilde\mu_{N|k+1}=\mu^*_{N+1|k}+e_N\in\mathcal Z_f$ by (T2), applied with $\mu'=\mu_k$.

    Hence $\mathcal P(\mu_{k+1})$ is feasible. The chance constraints follow from \cref{eq: det-smpc equiv} and \cref{cor: uniform cov bounds}.
\end{proof}

\begin{remark}
    \label{rem: chance constraint scope}
    The chance constraints hold under the learned model's \emph{predictive} distribution. The plant state constraint follows separately from \cref{asmp: state prediction error,eq: physical first step margin} under exact state feedback.
\end{remark}

\section{RESULTS}
\label{sec: results}
We test the shifted candidate of Theorem~\ref{thm: recursive feasibility} on a scalar bistable map, examine how the terminal constraint affects tracking in a predator-prey system, and evaluate obstacle avoidance for a differential drive robot when the common-gain search fails.

By Corollary~\ref{cor: horizon condition}, the terminal-radius interval is nonempty if and only if \cref{eq: horizon condition} holds. Table~\ref{tab: cpp-certificate-relaxation} evaluates this test using finite samples for the different systems discussed here. Further, both the bistable map and the predator-prey system also adhere to \cref{eq: physical first step margin}, with $\max(\epsilon_j/(c_j\bar{r}))$ for the 2 systems being less than $0.038$, and $0.72$ over the respective validation sets. Further, \cref{tab: controller-params} summarizes the modeling and controller parameters used for the different systems, denoted by Section and the equation. eDMD-MPC \cite{abtahi2026efficient} uses a polynomial basis such that the lifted dimension is equal to that of the GPK model for each system. GP-SMPC follows the method outlined by Hewing et. al \cite{hewing2020CautiousModelPredictive} using the Gaussian ARD kernel \cite{rasmussen2006GaussianProcessesMachine}. For further details about the numerical results, please see the shared code available at \url{https://github.com/abhigyan9/gpk-smpc}.

\begin{table*}[bt]
    \centering
    \caption{Empirical evaluation of the admissible prediction
        horizon condition (\cref{eq: horizon condition}) for each system}
    \label{tab: cpp-certificate-relaxation}
    \footnotesize
    \setlength{\tabcolsep}{8pt}
    \begin{tabular}{@{}llcccccc@{}}
        \toprule
         &                                        & \multicolumn{2}{c}{Contraction and margin}
         & \multicolumn{3}{c}{Mismatch estimates}
         &                                                                                                                    \\
        \cmidrule(lr){3-4}
        \cmidrule(lr){5-7}
        System
         & Estimation method
         & $\lambda$
         & $C\times10^2$
         & $\bar{r}\times10^3$
         & $\bar{o}\times10^4$
         & $g\times10^3$
         & $N_{\max}$                                                                                                         \\
        \midrule
        Bistable
         & In-box maxima
         & 0.2854                                 & 9.492                                      & 22.90 & 11.77 & 8.56  & 5    \\
        \midrule
        Predator-prey
         & In-box maxima, full inputs
         & 0.9508                                 & 16.61                                      & 17.33 & 3.15  & 11.27 & None \\
         & p90, full inputs
         & 0.9508                                 & 17.67                                      & 1.20  & 3.00  & 2.12  & 3    \\
         & p90, reduced inputs
         & 0.9506                                 & 13.88                                      & 0.90  & 3.07  & 1.13  & 5    \\
        \midrule
        Robot
         & No verified common gain
         & --                                     & --                                         & --    & --    & --    & --   \\
        \bottomrule
    \end{tabular}
    \par\vspace{3pt}
    \begin{minipage}{\textwidth}
        \footnotesize
        p90 denotes the marginal 90th-percentile estimates.
        None indicates that no positive prediction horizon
        satisfies \cref{eq: horizon condition}. Dashes indicate
        that the horizon condition could not be evaluated.
        $N_{\max}$ is computed using unrounded quantities.
    \end{minipage}
\end{table*}

\begin{table}[hbt]
    \centering
    \caption{Controller parameters for the different systems}
    \label{tab: controller-params}
    \footnotesize
    \setlength{\tabcolsep}{2pt}
    \begin{tabular}{@{}lccc@{}}
        \toprule
        \textbf{Parameters}
                                                                & \shortstack{\cref{subsec: bistable}\\\cref{eq: def bistable}}
                                                                & \shortstack{\cref{subsec: cpp}\\\cref{eq: def-cpp}}
                                                                & \shortstack{\cref{subsec: robot}\\\cref{eq: def diff-drive}}                                            \\
        \midrule
        Lifted dimension, $n_z$
                                                                & $2$                                                           & $10$       & $45$                       \\
        GP kernels \cite{rasmussen2006GaussianProcessesMachine} & Gaussian                                                      & Gaussian   & Matern-2.5                 \\
        GP centers, $p$
                                                                & $200$                                                         & $200$      & $100$                      \\
        Loss weights, $(w_1=w_3,\,w_2)$
                                                                & $(1,\,0)$                                                     & $(1,\,1)$  & $(1,\,1)$                  \\
        Training transitions $(\times 10^5)$
                                                                & $2$                                                           & $2$        & $2.56$                     \\
        Validation transitions $(\times 10^4)$
                                                                & $3$                                                           & $6$        & $6.4$                      \\
        \midrule
        Sampling interval, $\delta_t$
                                                                & $1$                                                           & $0.2$      & $0.1$s                     \\
        Prediction horizon, $N$
                                                                & $5$                                                           & $5$        & $10$                       \\
        State weight, $Q$
                                                                & $10$                                                          & $10\,I_2$  & $\text{diag}(1,1,0,0)^{*}$ \\
        Input weight, $R$
                                                                & $0.1$                                                         & $0.1\,I_4$ & $\text{diag}(0.5,\,1)$     \\
        State risk, $\beta_j$
                                                                & $0.10$                                                        & $0.10$     & $0.05^{**}$                \\
        Input risk, $\beta_l^u$
                                                                & $0.10$                                                        & $0.10$     & NA                         \\
        Terminal constraint
                                                                & Yes                                                           & Yes/No     & No                         \\
        Terminal radius, $\alpha$
                                                                & $0.0196$                                                      & $0.124$    & None                       \\
        \bottomrule
    \end{tabular}
    \vspace{2pt}
    {\footnotesize $^*$Terminal state weight, $Q_N=4Q_i,\ \forall i=0,\,\dots,\,N-1$}\\
    {\footnotesize $^{**}$Risk tolerance for obstacle avoidance.}
\end{table}

\subsection{Regulation of a Scalar Bistable Map}
\label{subsec: bistable}
Consider the scalar bistable system defined as
\begin{equation}
    x_{k+1}=1.15x_k-0.4x_k^3+0.6u_k,\quad |x_k|,\,|u_k|\leq 1
    \label{eq: def bistable}
\end{equation}
which has an unstable equilibrium at $x_k=0$, and 2 stable equilibria at $x=\pm\sqrt{3/8}$. We train the models on $2\times10^5$ transitions from uniformly sampled state-input pairs in the constrained region.
\begin{figure}[hbt]
    \centering
    \includegraphics[width=\columnwidth]{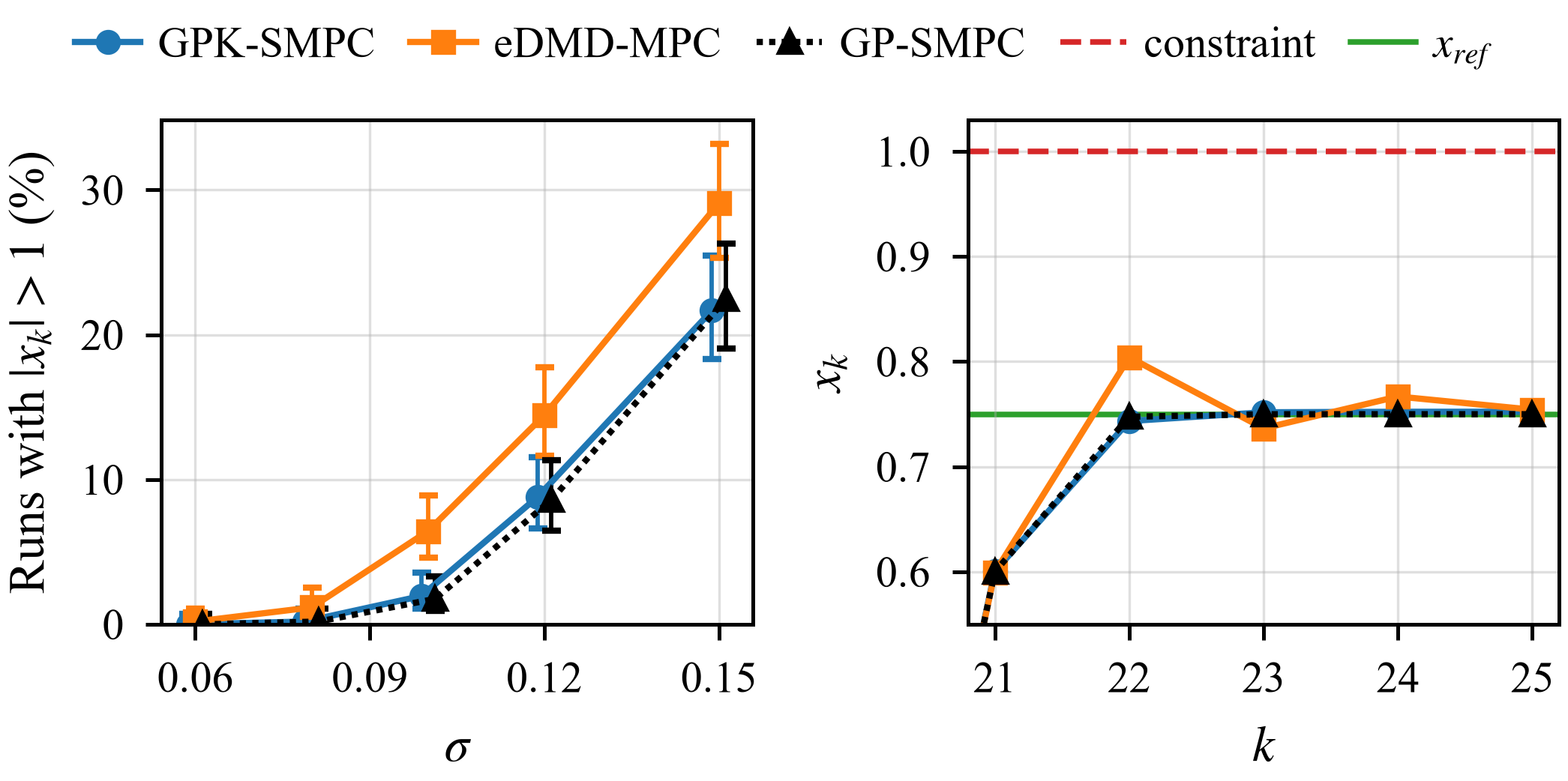}
    \caption{Reference tracking for the bistable map. Left: runs under process noise that violate $|x_k|\leq1$ at least once, with 512 runs at each noise-level; bars are p95 confidence intervals. Right: noise-free closed loop response for $x_{ref}=0.75$.}
    \label{fig: bistable}
\end{figure}

For the recursive feasibility certificate, we estimate $\bar{r}$ directly by the largest observed $\|w\|_P$ and $g$ from the validation dataset, and the largest admissible prediction horizon is $N_{max}=5$ (\cref{tab: cpp-certificate-relaxation}). Using the original design constants, we simulate 30 noise-free steps from 41 equally spaced initial states in $[-1,\,1]$ and GPK-SMPC (and every shifted candidate) remains feasible throughout, except for the initial conditions of $x_0=\pm1$. We then simulate the closed-loop system starting from $x_0=0.95$, with process noise in the plant and $x_{ref}$ changing between ${-0.3,\,0.4,\,-0.7,\,0,\,0.75}$ every 5 steps. Across 512 seeds for different Gaussian noise levels, the left panel of \cref{fig: bistable} shows the percentage of runs with state constraint violations. The increased constraint violation of eDMD-MPC \cite{abtahi2026efficient} can be attributed to the overshoot near $x_{ref}=0.75$ shown in the right panel of \cref{fig: bistable}.

\subsection{Controlled Predator-Prey System}
\label{subsec: cpp}
We now consider a controlled predator prey system with inhibited predation \cite{brauer1982coexistence, das2014bifurcation}. The dynamics for the prey ($P$) and predator ($Q$) populations under proportional harvesting $(E_P,\,E_Q)$ and additive restocking $(s_P,\,s_Q)$ are defined as
\begin{equation}
    \label{eq: def-cpp}
    \begin{split}
        \dot{P} & = P (1 - P/15) - f(P) Q - E_P P + s_P, \\
        \dot{Q} & = 0.36 f(P) Q - 0.2 Q - E_Q Q + s_Q,
    \end{split}
\end{equation}
where, $f(P)= P^2 / (20 + P^2)$ is a Holling type III function. We consider the task of regulating to $(7,\,4)$, subject to the state constraints $2\leq P \leq 12$ and $2 \leq Q \leq 10$, while the inputs are restricted to $E_P,\, E_Q \in [0,\,0.5]$ and $s_P,\, s_Q \in [0,\,1.5]$. We fit the BL-GPK model to $2{,}000$ randomly generated trajectories of 100 steps each.

\subsubsection{Effect of the mismatch estimates}
With the full input box, the maximum observed residual alone exceeds the available margin, $\bar{r}=0.01733>(1-\lambda)C=0.00817$, as shown in \cref{tab: cpp-certificate-relaxation}. Using the marginal 90th percentiles gives $N_{\max}=3$. Restricting harvesting to $[0,\,0.35]$ and restocking to $[0,\,1.05]$, while retaining the original steady input allows $N=5$, as illustrated in \cref{tab: cpp-certificate-relaxation}.

\subsubsection{Regulation and changes in reference}
\begin{figure*}[hbt]
    \centering
    \includegraphics[width=\textwidth]{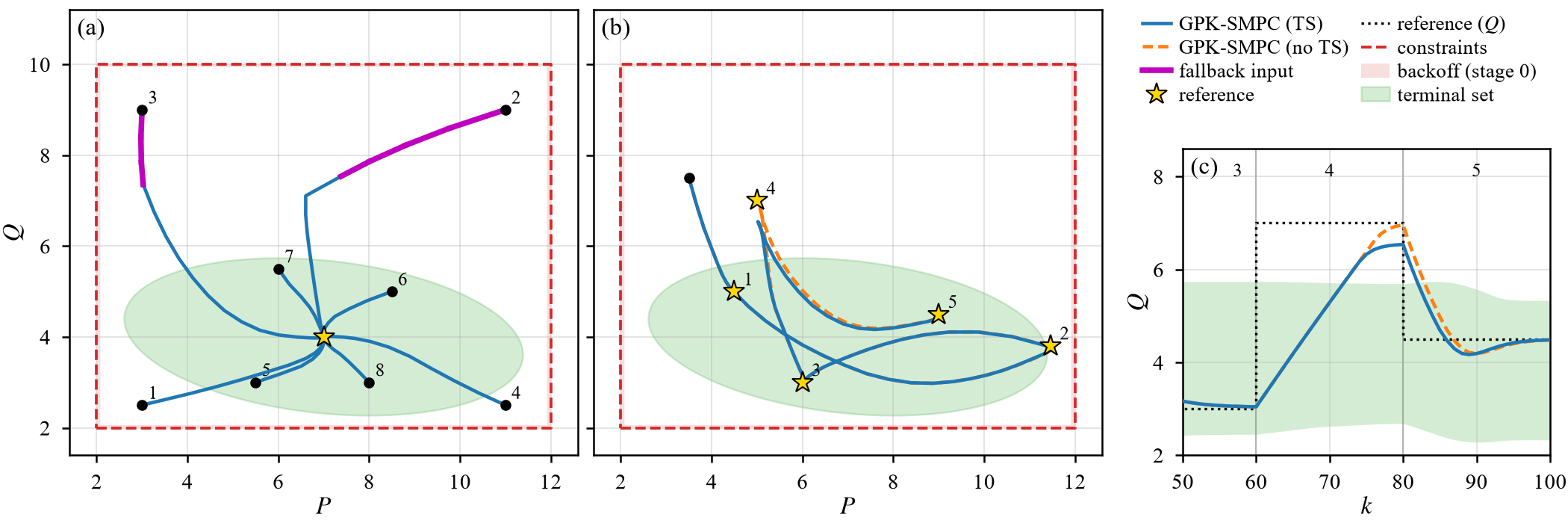}
    \caption{Predator-prey results with projected terminal set (shaded green) centered on $(7,\,4)$. (a) shows stabilization to $(7,4)$ (marked by the star) from random starts (numbered). Starts 2 and 3 are intially infeasible, leading to usage of the fallback input, $u_s$ (see \cref{subsec: smpc tightening}). (b) shows tracking of changing references (stars) by GPK-SMPC with and without the terminal set (TS/no-TS). (c) shows the corresponding time evolution of $Q$ when $Q_{ref}=7$.}
    \label{fig: cpp-combined}
\end{figure*}

Six of eight noise-free regulation runs from random initial conditions were initially feasible and required no fallback over 200 steps. The other two required three and four fallback steps at startup because of being too far from the terminal ellipsoid. The intially infeasible steps are marked by purple in \cref{fig: cpp-combined}(a). We next track five successive references by changing the stage cost while keeping the terminal set fixed (Fig.~\ref{fig: cpp-combined}(b)). Both variants reached the second reference within a tolerance of $0.1$, although it lies outside the projected terminal set. At the fourth reference, $(5,7)$, the terminal constraint limited the rise in $Q$. The segment ended at $Q=6.54$ with the constraint and $Q=6.96$ without it. Each constrained plan must still reach the terminal set in five predicted steps, which can limit tracking even when the desired populations satisfy the state bounds. Across 256-seed trials with Gaussian measurement noise ($\sigma_{P,\,Q}=0.5$), all three controllers, GPK-SMPC achieved tracking performance almost identical to eDMD-MPC \cite{abtahi2026efficient} and GP-SMPC \cite{hewing2020CautiousModelPredictive}, with the true states never violating any constraints for all of the controllers.

\subsection{Obstacle Avoidance for a Differential-Drive Robot}
\label{subsec: robot}
Finally, we consider the task of obstacle avoidance for a differential drive robot, which has been explored by recent works on Koopman operator-based MPC \cite{abtahi2026efficient,drgona2026cbfKMPC}. The kinematic unicycle model for the position ($X,\,Y$), speed ($v$), and orientation ($\theta$), is defined as
\begin{equation}
    \label{eq: def diff-drive}
    \dot{X} = v \cos\theta,\ \dot Y = v \sin\theta,\ \dot v = a,\ \dot \theta = \omega
\end{equation}
where, $a$ and $\omega$ are the controlled inputs representing the translational acceleration and angular velocity, respectively. Following the work of Abtahi et. al \cite{abtahi2026efficient}, we use the expanded feature vector $[X,\,Y,\,v,\,\theta,\,\sin\theta,\,\cos\theta,\,v\sin\theta,\,v\cos\theta]$ and include $X^2$ and $Y^2$ among the model outputs, for affine treatment of the obstacle avoidance constraints (see \cite{abtahi2026efficient} for details). The robot starts from the origin and needs to reach the goal at ($10,\,8$), while avoiding a moving obstacle. For the learned robot model, \cref{alg: gain} did not yield a verified common contraction. Furthermore, the moving obstacle introduces time-varying constraints, which lie outside the fixed constraint setting of \cref{thm: recursive feasibility}. We therefore set $L=0$ and retain the stage-dependent chance constraints, omitting the feasibility-based tightening and terminal ellipsoid.

\begin{figure*}[hbt]
    \centering
    \includegraphics[width=\textwidth]{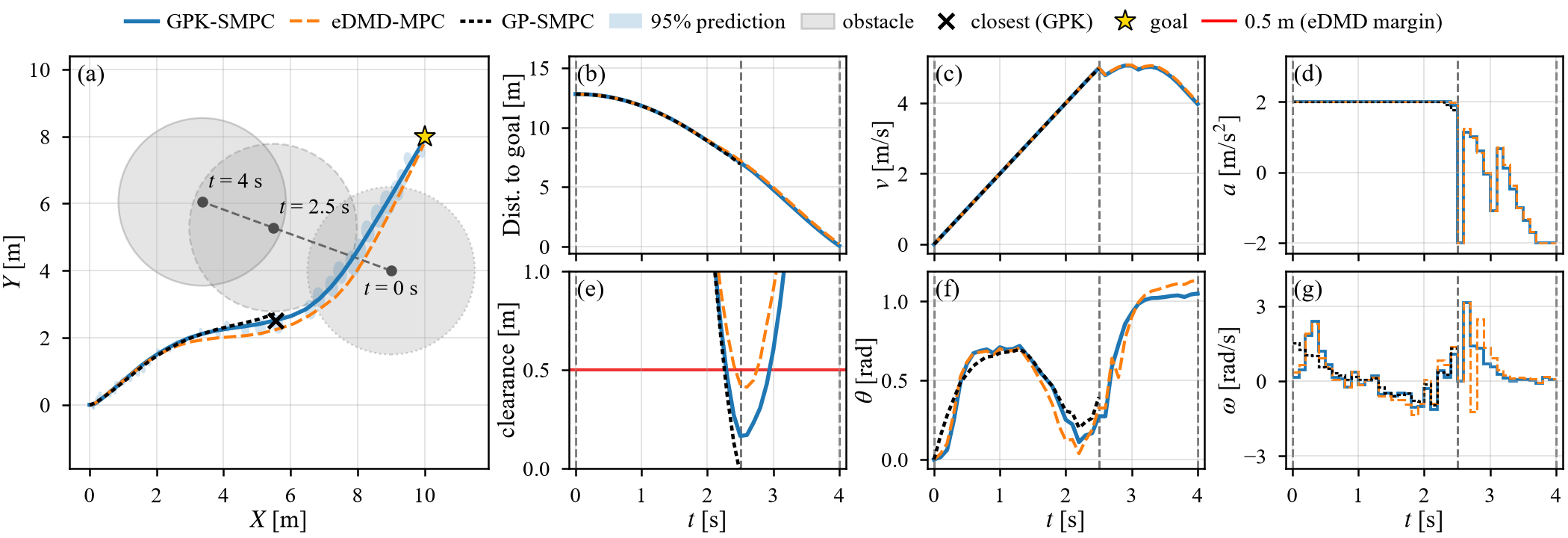}
    \caption{Trial with the smallest GPK-SMPC clearance. Gray disks show successive obstacle positions. The cross marks the robot's closest approach under GPK-SMPC, and the red ellipses show its one-step $2\sigma$ position predictions. The plotted eDMD-MPC uses a $0.5$\,m margin.}
    \label{fig: robot-traj}
\end{figure*}

\begin{table}[hbt]
    \centering
    \caption{Robot controller performance over 256 noise-seed
        trials. Values in parentheses denote added safety margins in cm.}
    \label{tab: robot-metrics}
    \footnotesize
    \setlength{\tabcolsep}{3pt}
    \begin{tabular}{@{}lcccc@{}}
        \toprule
        Controller
                      & \shortstack{Collisions/\\Goals}
                      & \shortstack{Control\\Effort\\(p50)}
                      & \shortstack{Clearance\\p05 (cm)}
                      & \shortstack{Solve Time\\p95 (ms)}                          \\
        \midrule
        \midrule
        eDMD-MPC (0)  & 107/149                             & 15.56 & $-4.9$ & 1.0 \\
        eDMD-MPC (50) & 0/256                               & 16.38 & 42.9   & 1.2 \\
        GP-SMPC (1)   & 105/151                             & 15.05 & $-5.1$ & 441 \\
        GPK-SMPC (0)  & 0/256                               & 16.03 & 18.7   & 1.8 \\ 
        \bottomrule
        \bottomrule
    \end{tabular}
\end{table}

We compare GPK-SMPC with eDMD-MPC \cite{abtahi2026efficient} and GP-SMPC~\cite{hewing2020CautiousModelPredictive}. Both stochastic controllers use a $5\%$ obstacle risk level, while eDMD-MPC was run with and without a 50cm safety margin, as per \cite{abtahi2026efficient}. We check physical clearance between robot and obstacle at ten substeps per control interval and count goal arrival within $0.25$\,m of the target. Notably, the GP-SMPC had grazing contact with the obstacle between control sampling steps even in noise-free simulations. Thus, a minimal 1cm safety margin was added to GP-SMPC. Across 256 trials, noise drawn randomly from uniform distributions ranging $\pm0.1$\,m, $0.1$\,m/s, and $1.5^\circ$, in position, speed and heading, respectively, were added to the measurements seen by the controllers. GPK-SMPC reached the goal in all 256 trials with no observed collisions and no added geometric margin. Its smallest observed clearance was $15.0$\,cm as shown in \cref{fig: robot-traj}. While the $0.5$\,m buffer also gave eDMD-MPC collision-free arrival in every trial, \cref{fig: robot-traj} shows how it violates its own margin. The supplementary material shows an animation of the figure. \cref{tab: robot-metrics} summarizes the results of the 256-seed study. Notably, GPK had a lower median control effort than eDMD-MPC with the safety margin, as shown in \cref{tab: robot-metrics}. For both Koopman controllers, the 95th percentile solution time was below $2$\,ms, whereas the GP-SMPC value exceeded the sampling period by $4.41$ times. These results demonstrate that GPK-SMPC can achieve collision-free navigation without additional geometric safety margins while retaining solve times comparable to deterministic Koopman MPC.

\section{CONCLUSIONS}
In this work, we extended Gaussian Process-based Koopman operator models to bilinear representations of controlled deterministic systems and developed a stochastic model predictive control (SMPC) algorithm for the linearized surrogate. The resulting deterministic formulation is a convex quadratically constrained quadratic program (QCQP), that admits s second-order cone program (SOCP) representation. We further establish sufficient conditions for recursive feasibility of the tightened problems.

We evaluate closed-loop constraint satisfaction and tracking performance on a scalar bistable map with process noise and a controlled predator-prey system with measurement noise. A robot obstacle avoidance task further demonstrates the chance-constraint-based safety of GPK-SMPC when recursive feasibility cannot be established under the proposed analysis. In Monte Carlo simulations with additive uniform measurement noise, the controller achieves collision-free arrival at the goal without the need for additional heuristic safety margin. Comparable deterministic Koopman MPC with a safety margin achieved similar safety performance at the cost of higher median control effort.

Future work will include extensions to stochastic systems with explicit treatment of process and measurement noise in the SMPC formulation, and relaxation of the recursive feasibility conditions and hardware implementation on autonomous vehicles in real world scenarios.

\appendix

\subsection*{Offline Computation of the Common Feedback Gain}\label{sec:rf-gain-comp}

From Corollary~\ref{cor: horizon condition}, a smaller contraction
factor $\lambda$ allows for larger prediction errors for a fixed
available constraint margin $C$. However, the choice of $P$ and $L$
also affects $C$ through the constraint sensitivity coefficients.
We therefore first minimize the contraction factor and subsequently
seek a gain and metric that reduce these sensitivities.

\emph{Polytopic representation.}
Since $\overline{B}(\mu)$ is affine in $\mu$,
Lemma~\ref{lem: stab fdbk} allows us to enforce contraction at the
vertices of a polytope enclosing $m(\mathbb{X})$. A bounding box
requires $2^{n_z}$ vertices and may be overly conservative.
We instead compute the convex hull \cite{barber1996quickhull}
of the lifted means of densely sampled states in $\mathbb{X}$
and inflate it about its centroid by a factor $1+\eta$.
Denote the resulting vertices by $\{\mu^{(a)}\}_{a=1}^{n_a}$
and let $\overline{B}_a=B+F(I_{n_u}\kron\mu^{(a)})$.

\emph{Minimizing the contraction factor.}
Following \cite{kohler2019linear}, for a fixed $\lambda$,
we formulate the semidefinite feasibility problem
    {\small{
            \begin{equation}
                \label{eq: gain feasibility}
                \begin{split}
                    \mathrm{LMI}(\lambda):\quad
                     & \text{find}\ Y\succeq I,\ Z\in\R^{n_u\times n_z} \\
                     & \text{s.t.}\quad
                    \begin{bmatrix}
                        \lambda^2Y         & (AY+\overline{B}_aZ)^\top \\
                        AY+\overline{B}_aZ & Y
                    \end{bmatrix}\succeq0,
                \end{split}
            \end{equation}
        }}
for $a=1,\dots,n_a$.
The normalization $Y\succeq I$ is without loss of generality,
since uniformly scaling $(Y,Z)$ preserves the gain, constraint
tightenings and terminal ellipsoid.
Increasing $\lambda$ adds a positive semidefinite term to the
upper-left block of each LMI, preserving feasibility.
We thus determine the smallest feasible $\lambda^\star$ by
bisection over $(0,\lambda_{\max}]$, with $\lambda_{\max}<1$,
minimizing $\operatorname{tr}(Y)$ at each iteration
\cite{boyd1994linear}.

\emph{Reducing constraint sensitivities.}
Normalizing the constraint rows by their positive steady-state margins gives
    {\small{
            \begin{equation*}
                \tilde H_j=\frac{H_jC_x}{h_j-H_jC_xz_s},\qquad
                \tilde D_l=\frac{D_l}{d_l-D_lu_s}.
            \end{equation*}
        }}
We solve \cref{eq: gain feasibility} again, minimizing
    {
        \small{
            \begin{equation*}
                \begin{aligned}
                    J_c              & \coloneq \sum_j\tilde H_jY\tilde H_j^\top
                    +\sum_l t_l+\kappa\|Z\|_F                                    \\
                    \text{s.t.}\quad &
                    \begin{bmatrix}
                        t_l                   & \tilde D_lZ \\
                        Z^\top\tilde D_l^\top & Y
                    \end{bmatrix}\succeq0,\quad \forall l.
                \end{aligned}
            \end{equation*}
        }
    }
By the Schur complement, the first two terms bound the sum of squared normalized constraint sensitivities, while the regularization term discourages large feedback gains.

\emph{Numerical verification.}
Each solution is accepted only if $\|P^{1/2}(A+\overline B_aL)P^{-1/2}\|_2\leq\lambda$ at every vertex, accounting for solver tolerances. If the final optimization fails verification at $\lambda^\star$, we progressively relax the contraction factor up to $\lambda_{\max}$. Algorithm~\ref{alg: gain} summarizes the offline computation.

\begin{algorithm}[ht]
    \caption{Offline Gain and Terminal Set Computation}
    \label{alg: gain}
    \begin{algorithmic}

        \State \textbf{Input:} BL-GPK model, constraint sets
        $\mathbb{X},\mathbb{U}$, steady state $(z_s,u_s)$,
        horizon $N$, $\lambda_{\max}$, $\delta$, $\eta$, $\kappa$

        \State \textbf{Initialize:} Construct the inflated
        convex hull of sampled lifted means with vertices
        $\{\mu^{(a)}\}_{a=1}^{n_a}$

        \State Compute $\overline{B}_a \gets
            B+F(I_{n_u}\kron\mu^{(a)})$, $a=1,\dots,n_a$

        \Statex \texttt{Minimize Contraction Factor:}

        \State Compute $\lambda^\star$ by bisection over
        $(0,\lambda_{\max}]$ to tolerance $\delta$, solving
        \cref{eq: gain feasibility} with objective
        $\min\operatorname{tr}(Y)$

        \Statex \texttt{Reduce Constraint Sensitivities:}

        \State Compute $(\bar\lambda,Y^*,Z^*)$ by minimizing
        $J_c$ at the smallest verified contraction factor
        $\bar\lambda\in[\lambda^\star,\lambda_{\max}]$

        \State Recover $P\gets(Y^*)^{-1}$,
        $L\gets Z^*P$

        \Statex \texttt{Evaluate Admissible Terminal Radii:}

        \State Compute $s,\bar r,g,c_j,c_l^u,\bar o,C$

        \State Compute $\rho_N,\tau_N$
        $\gets$ Eq.~\eqref{eq: def tightened tube}

        \State Determine the admissible $\alpha$-interval
        using Proposition~\ref{prop: terminal set}

        \State \Return $\bar\lambda,P,L$ and
        the admissible $\alpha$-interval

    \end{algorithmic}
\end{algorithm}

\begin{remark}[Empirical estimation of bounds]
    \label{rem: gain vertices}
    In the numerical experiments, containment of $m(\mathbb X)$
    in $\overline{\mathcal M}$ is assessed using held-out samples.
    We estimate $s$, $\bar r$ and $g$ from sampled data,
    using realized one-step changes $m(f_d(x,u))-m(x)$
    for $g$. The resulting feasibility test is empirical.
    Theorem~\ref{thm: recursive feasibility} requires uniform
    bounds over the prescribed operating region.
\end{remark}

\bibliographystyle{IEEEtran}
\bibliography{references}

@book{boyd1994linear,
  title={Linear matrix inequalities in system and control theory},
  author={Boyd, Stephen and El Ghaoui, Laurent and Feron, Eric and Balakrishnan, Venkataramanan},
  year={1994},
  publisher={SIAM}
}

@article{blanchini1999set,
  title={Set invariance in control},
  author={Blanchini, Franco},
  journal={Automatica},
  volume={35},
  number={11},
  pages={1747--1767},
  year={1999},
  publisher={Elsevier}
}

@article{van2000ubiquitous,
  title={The ubiquitous Kronecker product},
  author={Van Loan, Charles F},
  journal={Journal of computational and applied mathematics},
  volume={123},
  number={1-2},
  pages={85--100},
  year={2000},
  publisher={Elsevier}
}

@book{vandenberghe2004convex,
  title={Convex optimization},
  author={Vandenberghe, Lieven and Boyd, Stephen},
  volume={1},
  year={2004},
  publisher={Cambridge university press Cambridge}
}

@article{golub2003separable,
  title={Separable nonlinear least squares: the variable projection method and its applications},
  author={Golub, Gene and Pereyra, Victor},
  journal={Inverse problems},
  volume={19},
  number={2},
  pages={R1--R26},
  year={2003}
}

@article{barligea2023generalized,
  title={A generalized variable projection algorithm for least squares problems in atmospheric remote sensing},
  author={B{\"a}rligea, Adelina and Hochstaffl, Philipp and Schreier, Franz},
  journal={Mathematics},
  volume={11},
  number={13},
  pages={2839},
  year={2023},
  publisher={MDPI}
}

@article{baydin2018automatic,
  title={Automatic differentiation in machine learning: a survey},
  author={Baydin, Atilim Gunes and Pearlmutter, Barak A and Radul, Alexey Andreyevich and Siskind, Jeffrey Mark},
  journal={Journal of machine learning research},
  volume={18},
  number={153},
  pages={1--43},
  year={2018}
}

@article{gneiting2007probabilistic,
  title={Probabilistic forecasts, calibration and sharpness},
  author={Gneiting, Tilmann and Balabdaoui, Fadoua and Raftery, Adrian E},
  journal={Journal of the Royal Statistical Society Series B: Statistical Methodology},
  volume={69},
  number={2},
  pages={243--268},
  year={2007},
  publisher={Oxford University Press}
}

@article{barber1996quickhull,
  author  = {Barber, C. Bradford and Dobkin, David P. and Huhdanpaa, Hannu},
  title   = {The Quickhull Algorithm for Convex Hulls},
  journal = {ACM Transactions on Mathematical Software},
  volume  = {22}, number = {4}, pages = {469--483}, year = {1996}
}

@book{bertsekas2009convex,
  title={Convex optimization theory},
  author={Bertsekas, Dimitri P},
  volume={1},
  year={2009},
  publisher={Athena Scientific, Belmont}
}

@article{paszke2019pytorch,
  title={Pytorch: An imperative style, high-performance deep learning library},
  author={Paszke, Adam and Gross, Sam and Massa, Francisco and Lerer, Adam and Bradbury, James and Chanan, Gregory and Killeen, Trevor and Lin, Zeming and Gimelshein, Natalia and Antiga, Luca and others},
  journal={Advances in neural information processing systems},
  volume={32},
  year={2019}
}

@article{kingma2014adam,
  title={Adam: A method for stochastic optimization},
  author={Kingma, Diederik P and Ba, Jimmy},
  journal={arXiv preprint arXiv:1412.6980},
  year={2014}
}

@article{tan2026koopman,
  title={A Koopman--Polynomial Chaos Framework for SMPC of Nonlinear Stochastic Processes},
  author={Tan, Wallace Gian Yion and Iliakis, Efstathios and Wu, Liang and Drgona, Jan and Braatz, Richard D},
  journal={arXiv preprint arXiv:2610.24105},
  year={2026}
}

@article{liu2026koopman,
  title={Koopman-Based Stochastic Model Predictive Control with Partial Probabilistic Information for Nonlinear Systems},
  author={Liu, Gaoqi and Li, Bin},
  journal={Electronics},
  volume={15},
  number={17},
  pages={4012},
  year={2026},
  publisher={MDPI}
}

@inproceedings{kamthe2018data,
  title={Data-efficient reinforcement learning with probabilistic model predictive control},
  author={Kamthe, Sanket and Deisenroth, Marc},
  booktitle={International conference on artificial intelligence and statistics},
  pages={1701--1710},
  year={2018},
  organization={PMLR}
}

@article{bradford2020StochasticDataDriven,
  author    = {Bradford, Eric and Imsland, Lars and Zhang, Dongda and del Rio Chanona, Ehecatl Antonio},
  title     = {Stochastic Data-Driven Model Predictive Control Using {Gaussian} Processes},
  journal   = {Computers \& Chemical Engineering},
  volume    = {139},
  pages     = {106844},
  year      = {2020},
  doi       = {10.1016/j.compchemeng.2020.106844}
}

@article{zhang2022robust,
  title={Robust tube-based model predictive control with Koopman operators},
  author={Zhang, Xinglong and Pan, Wei and Scattolini, Riccardo and Yu, Shuyou and Xu, Xin},
  journal={Automatica},
  volume={137},
  pages={110114},
  year={2022},
  publisher={Elsevier}
}

@article{mayne2005robust,
  title={Robust model predictive control of constrained linear systems with bounded disturbances},
  author={Mayne, David Q and Seron, Mar{\'\i}a M and Rakovi{\'c}, Sa{\v{s}}a V},
  journal={Automatica},
  volume={41},
  number={2},
  pages={219--224},
  year={2005},
  publisher={Elsevier}
}

@article{chisci2001systems,
  title={Systems with persistent disturbances: predictive control with restricted constraints},
  author={Chisci, Luigi and Rossiter, J Anthony and Zappa, Giovanni},
  journal={Automatica},
  volume={37},
  number={7},
  pages={1019--1028},
  year={2001},
  publisher={Elsevier}
}

@article{mayne2000constrained,
  title={Constrained model predictive control: Stability and optimality},
  author={Mayne, David Q and Rawlings, James B and Rao, Christopher V and Scokaert, Pierre OM},
  journal={Automatica},
  volume={36},
  number={6},
  pages={789--814},
  year={2000},
  publisher={Elsevier}
}

@article{mesbah2016stochastic,
  title={Stochastic model predictive control: An overview and perspectives for future research},
  author={Mesbah, Ali},
  journal={IEEE Control Systems Magazine},
  volume={36},
  number={6},
  pages={30--44},
  year={2016},
  publisher={IEEE}
}

@article{kohler2020computationally,
  title={A computationally efficient robust model predictive control framework for uncertain nonlinear systems},
  author={K{\"o}hler, Johannes and Soloperto, Raffaele and M{\"u}ller, Matthias A and Allg{\"o}wer, Frank},
  journal={IEEE Transactions on Automatic Control},
  volume={66},
  number={2},
  pages={794--801},
  year={2020},
  publisher={IEEE}
}

@inproceedings{kohler2019linear,
  title={Linear robust adaptive model predictive control: Computational complexity and conservatism},
  author={K{\"o}hler, Johannes and Andina, Elisa and Soloperto, Raffaele and M{\"u}ller, Matthias A and Allg{\"o}wer, Frank},
  booktitle={2019 IEEE 58th Conference on Decision and Control (CDC)},
  pages={1383--1388},
  year={2019},
  organization={IEEE}
}

@article{kanai2023lifted,
  title={Lifted bilinear model-based linear model predictive control with scalability},
  author={Kanai, Masaki and Yamakita, Masaki},
  journal={IFAC-PapersOnLine},
  volume={56},
  number={2},
  pages={9405--9410},
  year={2023},
  publisher={Elsevier},
  notes={linearizes bilinear-Koopman model about the optimal predicted states from previous MPC solve (called prior-predicted states). A-matrix remains unmodified.}
}

@article{bruder2021advantages,
  title={Advantages of bilinear Koopman realizations for the modeling and control of systems with unknown dynamics},
  author={Bruder, Daniel and Fu, Xun and Vasudevan, Ram},
  journal={IEEE Robotics and Automation Letters},
  volume={6},
  number={3},
  pages={4369--4376},
  year={2021},
  publisher={IEEE}
}

@inproceedings{lian2019LearningFeatureMaps,
  title = {Learning {{Feature Maps}} of the {{Koopman Operator}}: {{A Subspace Viewpoint}}},
  shorttitle = {Learning {{Feature Maps}} of the {{Koopman Operator}}},
  booktitle = {2019 {{IEEE}} 58th {{Conference}} on {{Decision}} and {{Control}} ({{CDC}})},
  author = {Lian, Yingzhao and Jones, Colin N.},
  year = 2019,
  month = dec,
  pages = {860--866},
  publisher = {IEEE},
  address = {Nice, France},
  doi = {10.1109/CDC40024.2019.9029189},
  isbn = {978-1-7281-1398-2},
  langid = {english},
}

@article{lian2020gaussian,
  title = {On Gaussian Process Based Koopman Operators},
  author = {Lian, Yingzhao and Jones, Colin N.},
  journal = {IFAC-PapersOnLine},
  volume = {53},
  number = {2},
  pages = {449-455},
  year = {2020},
  note = {21st IFAC World Congress},
  issn = {2405-8963},
  doi = {10.1016/j.ifacol.2020.12.217},
}

@article{loya2023KoopmanOperatorBased,
  title = {Koopman {{Operator Based Predictive Control With}} a {{Data Archive}} of {{Observables}}},
  author = {Loya, Kartik and Buzhardt, Jake and Tallapragada, Phanindra},
  year = 2023,
  month = jul,
  journal = {ASME Letters in Dynamic Systems and Control},
  volume = {3},
  number = {3},
  pages = {031009},
  issn = {2689-6117, 2689-6125},
  doi = {10.1115/1.4063604},
}

@article{majumdar2026inverted,
  title={Inverted Gaussian Process Optimization for Probabilistic Koopman Operator Discovery},
  author={Majumdar, Abhigyan and Mojahed, Navid and Nazari, Shima},
  journal={IEEE Access},
  year={2026},
  publisher={IEEE}
}

@inproceedings{abtahi2026efficient,
  title={Efficient Optimal Path Planning in Dynamic Environments Using Koopman MPC},
  author={Abtahi, Mohammad and Mojahed, Navid and Nazari, Shima},
  booktitle={2026 American Control Conference (ACC)},
  pages={1061--1068},
  year={2026},
  organization={IEEE}
}

@article{drgona2026cbfKMPC,
  title={Koopman-Based Linear MPC for Safe Control using Control Barrier Functions},
  author={Liu, Shuo and Wu, Liang and Zhang, Dawei and Drgona, Jan and Belta, Calin and others},
  journal={arXiv preprint arXiv:2603.21070},
  year={2026}
}

@article{qin2005novel,
  title={A novel subspace identification approach with enforced causal models},
  author={Qin, S Joe and Lin, Weilu and Ljung, Lennart},
  journal={Automatica},
  volume={41},
  number={12},
  pages={2043--2053},
  year={2005},
  publisher={Elsevier}
}

@inproceedings{abtahi2025multi,
  title={Multi-step deep koopman network (mdk-net) for vehicle control in frenet frame},
  author={Abtahi, Mohammad and Rabbani, Mahdis and Abdolmohammadi, Armin and Nazari, Shima},
  booktitle={2025 IEEE/RSJ International Conference on Intelligent Robots and Systems (IROS)},
  pages={959--965},
  year={2025},
  organization={IEEE}
}

@article{brauer1982coexistence,
  title={Coexistence properties of some predator-prey systems under constant rate harvesting and stocking},
  author={Brauer, Fred and Soudack, AC},
  journal={Journal of Mathematical Biology},
  volume={12},
  number={1},
  pages={101--114},
  year={1982},
  publisher={Springer}
}

@article{das2014bifurcation,
  title={Bifurcation Analysis of a Delayed Predator-Prey Model with Holling Type III Functional Response and Predator Harvesting},
  author={Das, Uttam and Kar, TK},
  journal={Journal of Nonlinear Dynamics},
  volume={2014},
  number={1},
  pages={543041},
  year={2014},
  publisher={Wiley Online Library}
}

@article{mohanan2018SurveyRoboticMotion,
  author  = {Mohanan, M. G. and Salgoankar, Ambuja},
  title   = {A Survey of Robotic Motion Planning in Dynamic Environments},
  journal = {Robotics and Autonomous Systems},
  volume  = {100},
  pages   = {171--185},
  year    = {2018},
  doi     = {10.1016/j.robot.2017.10.011}
}

@article{worthmann2016ModelPredictiveControl,
  author  = {Worthmann, Karl and Mehrez, Mohamed W. and Zanon, Mario and Mann, George K. I. and Gosine, Raymond G. and Diehl, Moritz},
  title   = {Model Predictive Control of Nonholonomic Mobile Robots Without Stabilizing Constraints and Costs},
  journal = {IEEE Transactions on Control Systems Technology},
  volume  = {24},
  number  = {4},
  pages   = {1394--1406},
  year    = {2016},
  doi     = {10.1109/TCST.2015.2488589}
}

@article{koopman1931HamiltonianSystemsTransformation,
  title = {Hamiltonian {{Systems}} and {{Transformation}} in {{Hilbert Space}}},
  author = {Koopman, B. O.},
  year = 1931,
  month = may,
  journal = {Proceedings of the National Academy of Sciences},
  volume = {17},
  number = {5},
  pages = {315--318},
  doi = {10.1073/pnas.17.5.315},
}

@article{mezic2005SpectralPropertiesDynamical,
  title = {Spectral {{Properties}} of {{Dynamical Systems}}, {{Model Reduction}} and {{Decompositions}}},
  author = {Mezi{\'c}, Igor},
  year = 2005,
  month = aug,
  journal = {Nonlinear Dynamics},
  volume = {41},
  number = {1-3},
  pages = {309--325},
  doi = {10.1007/s11071-005-2824-x},
}

@article{williams2015DataDrivenApproximation,
  title = {A {{Data}}--{{Driven Approximation}} of the {{Koopman Operator}}: {{Extending Dynamic Mode Decomposition}}},
  author = {Williams, Matthew O. and Kevrekidis, Ioannis G. and Rowley, Clarence W.},
  year = 2015,
  month = dec,
  journal = {Journal of Nonlinear Science},
  volume = {25},
  number = {6},
  pages = {1307--1346},
  doi = {10.1007/s00332-015-9258-5},
}

@article{korda2018ConvergenceExtendedDynamic,
  title = {On {{Convergence}} of {{Extended Dynamic Mode Decomposition}} to the {{Koopman Operator}}},
  author = {Korda, Milan and Mezi{\'c}, Igor},
  year = 2018,
  month = apr,
  journal = {Journal of Nonlinear Science},
  volume = {28},
  number = {2},
  pages = {687--710},
  doi = {10.1007/s00332-017-9423-0},
}

@article{brunton2022ModernKoopmanTheory,
  author  = {Brunton, Steven L. and Budi{\v{s}}i{\'c}, Marko and Kaiser, Eurika and Kutz, J. Nathan},
  title   = {Modern {Koopman} Theory for Dynamical Systems},
  journal = {SIAM Review},
  volume  = {64},
  number  = {2},
  pages   = {229--340},
  year    = {2022},
  doi     = {10.1137/21M1401243}
}

@article{goswami2022BilinearizationReachabilityOptimal,
  author  = {Goswami, Debdipta and Paley, Derek A.},
  title   = {Bilinearization, Reachability, and Optimal Control of Control-Affine Nonlinear Systems: A {Koopman} Spectral Approach},
  journal = {IEEE Transactions on Automatic Control},
  volume  = {67},
  number  = {6},
  pages   = {2715--2728},
  year    = {2022},
  doi     = {10.1109/TAC.2021.3088802}
}

@misc{bevanda2025KoopmanEquivariantGaussianProcesses,
  title = {Koopman-{{Equivariant Gaussian Processes}}},
  author = {Bevanda, Petar and Beier, Max and Lederer, Armin and Capone, Alexandre and Sosnowski, Stefan and Hirche, Sandra},
  year = 2025,
  month = feb,
  number = {arXiv:2502.06645},
  eprint = {2502.06645},
  primaryclass = {cs},
  publisher = {arXiv},
  doi = {10.48550/arXiv.2502.06645},
  archiveprefix = {arXiv},
}

@article{kim2025KSMPCKoopmanOperatorBased,
  title = {K-{{SMPC}}: {{Koopman Operator-Based Stochastic Model Predictive Control}} for {{Enhanced Lateral Control}} of {{Autonomous Vehicles}}},
  author = {Kim, Jin Sung and Quan, Ying Shuai and Chung, Chung Choo and Choi, Woo Young},
  year = 2025,
  journal = {IEEE Access},
  volume = {13},
  pages = {13944--13958},
  doi = {10.1109/ACCESS.2025.3530984},
}

@book{rasmussen2006GaussianProcessesMachine,
  author    = {Rasmussen, Carl Edward and Williams, Christopher K. I.},
  title     = {{Gaussian} Processes for Machine Learning},
  publisher = {The MIT Press},
  year      = {2006},
  doi       = {10.7551/mitpress/3206.001.0001}
}

@article{hewing2020CautiousModelPredictive,
  author    = {Hewing, Lukas and Kabzan, Juraj and Zeilinger, Melanie N.},
  title     = {Cautious Model Predictive Control Using {Gaussian} Process Regression},
  journal   = {IEEE Transactions on Control Systems Technology},
  volume    = {28},
  number    = {6},
  pages     = {2736--2743},
  year      = {2020},
  doi       = {10.1109/TCST.2019.2949757}
}

@article{hewing2020LearningBasedModel,
  author    = {Hewing, Lukas and Wabersich, Kim P. and Menner, Marcel and Zeilinger, Melanie N.},
  title     = {Learning-Based Model Predictive Control: Toward Safe Learning in Control},
  journal   = {Annual Review of Control, Robotics, and Autonomous Systems},
  volume    = {3},
  number    = {1},
  pages     = {269--296},
  year      = {2020},
  doi       = {10.1146/annurev-control-090419-075625}
}

@article{scampicchio2025GaussianProcessesDynamics,
  author    = {Scampicchio, Anna and Arcari, Elena and Lahr, Amon and Zeilinger, Melanie N.},
  title     = {{Gaussian} Processes for Dynamics Learning in Model Predictive Control},
  journal   = {Annual Reviews in Control},
  volume    = {60},
  pages     = {101034},
  year      = {2025},
  doi       = {10.1016/j.arcontrol.2025.101034}
}

@article{zhu2019ChanceConstrainedCollision,
  author  = {Zhu, Hai and Alonso-Mora, Javier},
  title   = {Chance-Constrained Collision Avoidance for {MAVs} in Dynamic Environments},
  journal = {IEEE Robotics and Automation Letters},
  volume  = {4},
  number  = {2},
  pages   = {776--783},
  year    = {2019},
  doi     = {10.1109/LRA.2019.2893494},
}

\end{document}